\documentclass[journal]{IEEEtran}
\IEEEoverridecommandlockouts
\usepackage{verbatim}
\usepackage{cite}
\usepackage{amsmath,amssymb,amsfonts}
\usepackage{graphicx}
\usepackage{textcomp}
\usepackage{xcolor}
\usepackage{subfigure}
\usepackage[graphicx]{realboxes}
\usepackage{algorithm}
\usepackage{algorithmic}
\usepackage{textcomp}
\usepackage{stfloats}
\usepackage{array}                                     
\usepackage{float} 
\usepackage{url}
\usepackage{array}
\usepackage{multirow}
\usepackage{booktabs}
\usepackage{diagbox}
\newtheorem{remark}{Remark}

\begin{document}

\title
{
	Radar-Enabled Integrated Sensing and Backscatter Communication Systems in Mobile Scenarios
	\thanks{Part of this work was presented in IEEE International Conference on Communications (ICC) 2025 \cite{re:my-paper-2025-1}.}
}

\author{Shanxing Zeng, Xiaoyan Kuai\thanks{S. Zeng and X. Kuai are with the National Key Laboratory of Wireless Communication, University of Electronic Science and Technology of China (UESTC), Chengdu 611731, China (e-mails: sx\_zeng@std.uestc.edu.cn, xy\_kuai@uestc.edu.cn).}, \emph{Member, IEEE},
	\and
	and Ying-Chang Liang\thanks{Y.-C. Liang is with the Center for Intelligent Networking and Communications (CINC), University of Electronic Science and Technology of China (UESTC), Chengdu 611731, China (e-mail: liangyc@ieee.org).}, \emph{Fellow, IEEE}
}

\maketitle

\begin{abstract}	
	In this paper, we propose a novel design for radar-enabled integrated sensing and backscatter communication (R-ISABC) system for 6G networks.
	In the R-ISABC system, the receiver estimates the positions and velocities of multiple targets and simultaneously detects the symbols transmitted by backscatter devices (BDs) attached to the targets.
	However, it becomes highly challenging to facilitate these tasks, due to the tight coupling between the target parameters (angles of arrival (AoAs) and the Doppler frequencies) and BD symbols.
	To overcome these challenges, we first formulate the received multi-antenna discrete signal model using three terms: the steering vector term, the coupling term comprising the equivalent BD symbols and the inter-symbol Doppler shifts, and the coupling term consisting of the components of incident radar signals and the intra-symbol Doppler shifts.
	By leveraging the periodicity of the radar signal and rearranging the sampled signals, we reformulate the discrete signal model into explicit third-order tensor models.
	Next, we design a singular value decomposition (SVD)- and eigenvalue decomposition (EVD)-based CANDECOMP/PARAFAC decomposition (CPD) scheme, and then design a joint framework to estimate the AoAs and Doppler frequencies of targets and to detect the corresponding BD symbols.
	We also derive the Cramér-Rao lower bound (CRLB) performance of parameter estimates.
	Finally, numerous simulation results are provided to verify the effectiveness and superior performance of the proposed R-ISABC system design as compared to conventional schemes.
\end{abstract}

\begin{IEEEkeywords}
	Radar-enabled integrated sensing and backscatter communication, parameter estimation, BD symbol detection, Cramér-Rao lower bound.
\end{IEEEkeywords}

\section{Introduction}
\label{sec:intro}

Integrated sensing and communication (ISAC) has arisen as an important enabler for 6G networks, due to its potential to support a wide array of emerging applications such as low-altitude economy \cite{re:gpntts2024}. 
Radar sensing is one of the core modules for ISAC, and is expected to provide high-precision positioning, tracking, as well as imaging and reconstruction.
Radar sensing can be further categorized into monostatic sensing, bistatic sensing, and multistatic sensing paradigms \cite{re:book-radar-2012}.
Monostatic sensing places the transmitter (TX) and receiver (RX) at the same location. 
Owing to its simple architecture, it is the most commonly deployed sensing paradigm \cite{re:book-radar-2012}. 
However, single-view observation of monostatic sensing inherently leads to blind zones and limited geometric diversity.
Bistatic sensing separates the TX and RX in space, thereby introducing additional geometric diversity \cite{re:bistatic-radar-2005}.  
Multistatic sensing deploys multiple TX or RX nodes to form a cooperative sensing network. 
By leveraging multi-view observations, multistatic sensing can improve detection probability, enhance sensing coverage, and significantly increase positioning and imaging accuracy \cite{re:multistatic-radar-2018}.

Despite the significant advancements achieved by extensive research efforts in radar sensing, target identification, which needs to acquire the identity information of the targets, remains a challenging issue. 
Under conventional radar sensing frameworks, targets merely reflect the incident sensing signals without embedding any identity-related information into the echo signals. 
As a result, the RX can only estimate physical parameters such as the angles of arrival (AoAs) and Doppler frequencies. 
Lacking identification capability prevents radar sensing from meeting the requirements of many emerging scenarios, such as low-altitude economy \cite{re:lawn-2025}. 
Specifically, in low-altitude monitoring, the radar sensing system can localize and track unmanned aerial vehicles (UAVs) but can not distinguish whether a detected UAV is authorized or unauthorized.

To solve this identification problem, inspired by the paradigm that in vehicle management systems roadside units can identify vehicles by extracting license plate information through cameras \cite{re:vehicle-plate-2016}, in this paper we propose to use backscatter devices (BDs) as the electronic license plates of targets and develop a new target identification scheme based on backscatter communication (BC).
BC is a low-power communication paradigm in which BDs switch their load impedances according to pre-configured information sequences to reflect and modulate the incident ambient radio frequency (RF) signals \cite{re:ambc-2013}. 
BC can be further categorized into monostatic BC and bistatic BC. 
In the past decade, a large body of research on BC has emerged, covering topics such as channel modeling and capacity analysis \cite{re:ambc-performance-2016}, waveform design and signal detection \cite{re:modulation-2016}, beamforming and resource management \cite{re:bc-ris-2022}, multiple access and networking \cite{re:bc-multiple-access-2018}, as well as system prototyping and validation \cite{re:bc-yuanxing-2022}.
Besides, in state-of-the-art BC paradigms, battery-free BDs can harvest energy from ambient RF signals to sustain their information transmission operations \cite{re:bc-survey-2023}.
Therefore, based on the above developments in BC, we propose to equip each target (eg., the UAV) with a BD, forming the target-BD pair.
Specific portions of the BD’s preloaded information sequence are assigned as the target’s pre-registered identity information.
After receiving the backscattered signals from target-BDs, the RX detects the BD symbols to acquire the identity information of the targets.

Motivated by the concept of symbiotic radio (SR) \cite{re:sr-concept-2020} and the characteristic that BC requires an external RF source, we integrate this BC-based target identification system with the multistatic sensing system to form a radar-enabled integrated sensing and backscatter communication (R-ISABC) system, thereby improving resource utilization and enabling reciprocal sharing.
On the one hand, the BDs can exploit the radar signals to convey identity information. 
On the other hand, the existence of BDs increases radar-cross sections (RCSs), consequently strengthening the reflected signals and leading to higher sensing precision.
The transmission of identity information also naturally resolves the data association problem among multiple nodes in the multistatic sensing paradigm.

At present, most related works adopt communication signals to enable ISABC systems \cite{re:isabc-songminshixiong-2025,re:isabc-xinyueshijie-2024,re:isabc-yuanming-performance-2024,re:isabc-zongyao-bisac-2024}, such as orthogonal frequency-division multiplexing (OFDM) signals. 
In addition, several studies have also employed frequency modulated continuous wave (FMCW) radar signals to enable ISABC systems \cite{re:r-isabc-2015,re:r-isabc-2023-1,re:r-isabc-2023-2,re:r-isabc-2024}.
In \cite{re:r-isabc-2015}, the TX emits FMCW signals to measure the ranges of multiple nodes and simultaneously decodes the BD information, and the feasibility of this FMCW-enabled ISABC system is validated through hardware experiments. 
By contrast, \cite{re:r-isabc-2023-1} designs a new metamaterial-based BD to achieve a stable electromagnetic response over wide frequency and angular ranges, and further demonstrates its effectiveness within an FMCW-enabled ISABC system.
Both \cite{re:r-isabc-2023-2} and \cite{re:r-isabc-2024} integrate a downlink information transmission mechanism into the FMCW-enabled ISABC framework, where the TX is capable of writing information into the BD, localizing the BD through FMCW-based ranging, and simultaneously demodulating the BD's uplink information.

In this paper, we propose a novel R-ISABC system design in mobile scenarios for 6G networks.
In this system, target-BDs harness incident radar signals to transmit their information through BC, and two multi-antenna RXs are employed to receive the backscattered signals from target-BDs. 
The transmitted information consists of two parts: targets’ identity information such as identity codes, and some other important information such as collected data.
From the received signals, the signal processing center (SPC) estimates the positions and velocities of multiple targets and also detects the symbols transmitted by the attached BDs. 
Based on the detected BD symbols, the SPC identifies these targets and acquires other important information.
Application scenarios of this R-ISABC system are extensive. 
For instance, we consider a low-altitude surveillance scenario where the ground station (assumed to be the SPC) employs a multistatic sensing network to monitor UAVs. 
The BD is attached to the UAV, which can convey the UAV's identity information and sensor-collected data (eg., ambient temperature and humidity) to the SPC.

It is worth noting that existing works \cite{re:r-isabc-2015,re:r-isabc-2023-1,re:r-isabc-2023-2,re:r-isabc-2024} investigate monostatic FMCW-enabled ISABC systems operating in static scenarios, where only the ranges of targets are measured. 
In contrast, our work considers a multistatic R-ISABC system operating in mobile scenarios, where the RXs are required to jointly estimate the positions and velocities of multiple target-BDs. 
Moreover, the radar probing waveform in our framework is not restricted to FMCW but can be any periodic radar sensing signal.
These aspects constitute the fundamental differences between our work and these FMCW-enabled ISABC works \cite{re:r-isabc-2015,re:r-isabc-2023-1,re:r-isabc-2023-2,re:r-isabc-2024}.
In addition, we note that \cite{re:radar-ambc-2023,re:radar-ambc-2024} employ periodic radar signals to enable ambient backscatter communication (AmBC) systems and investigate the corresponding BD information encoding and decoding schemes in static scenarios. 
Compared with \cite{re:radar-ambc-2023,re:radar-ambc-2024}, our work focuses on dynamic environments, where the RXs must not only demodulate the BD information but also estimate the positions and velocities of multiple target-BDs.
To the best of our knowledge, this is the first work to leverage the radar signal to enable the ISABC system in mobile scenarios.
The main contributions of this work are summarized as follows:
\begin{itemize}
	\item 	
	We propose a novel R-ISABC system for mobile scenarios, which can be viewed as an integration of a multistatic sensing system and a BC-based target identification system. 
	Compared with conventional multistatic sensing systems, the R-ISABC system is capable of estimating the targets’ positions and velocities while simultaneously acquiring their identity information through BC.
	In contrast to existing monostatic FMCW-enabled ISABC systems, the R-ISABC system operates in mobile scenarios and does not restrict the radar waveform to FMCW.
	Instead, it accommodates any periodic radar sensing signal.
	Furthermore, in the R-ISABC system, the SPC does not require knowledge of the exact radar waveform throughout the entire process.
	Nevertheless, due to the tight coupling between the target parameters and the BD symbols, it is necessary to develop a new system design that can jointly perform parameter estimation and symbol detection.
	\item 
	We first formulate the received discrete signal model using three terms: the steering vector term, the coupling term composed of the equivalent BD symbols and the inter-symbol Doppler shifts, and the coupling term consisting of incident radar signals and the intra-symbol Doppler shifts.
	Different from existing ISABC works, we incorporate not only the backscattered component from the BD antennas, but also the reflected component from the physical surfaces of target-BDs that is usually overlooked. 
	Besides, to eliminate the inter-symbol interference (ISI) caused by transmission delays, we adopt a zero-padded BD symbol pattern.	
	Furthermore, by leveraging the periodicity of the emitted radar signal and rearranging the sampled signals, we reformulate the discrete signal model into explicit third-order tensor models.
	\item 
	Based on reformulated third-order tensor models, we propose a singular value decomposition (SVD)- and eigenvalue decomposition (EVD)-based CANDECOMP/PARAFAC decomposition (CPD) scheme.
	Subsequently, we propose a joint parameter estimation and BD symbol detection algorithm to estimate the AoAs and Doppler frequencies of targets and detect the corresponding BD symbols.
	Then, we design the parameter association and link combination modules, and also derive the expressions for estimating positions and velocities of targets using the obtained AoAs and Doppler frequencies.
	\item 
	We derive the Cramér-Rao lower bound (CRLB) performance of parameter estimation.
	Then, numerous simulation results are provided to verify the effectiveness and superior performance of the proposed R-ISABC system design.
	For example, the AoA estimation errors of the proposed design achieve the corresponding CRLBs starting from a signal-to-noise ratio (SNR) of $-$10 dB.
\end{itemize}

\begin{figure*}[htb]
	\centering
	\includegraphics[height=6.5cm,width=12cm]{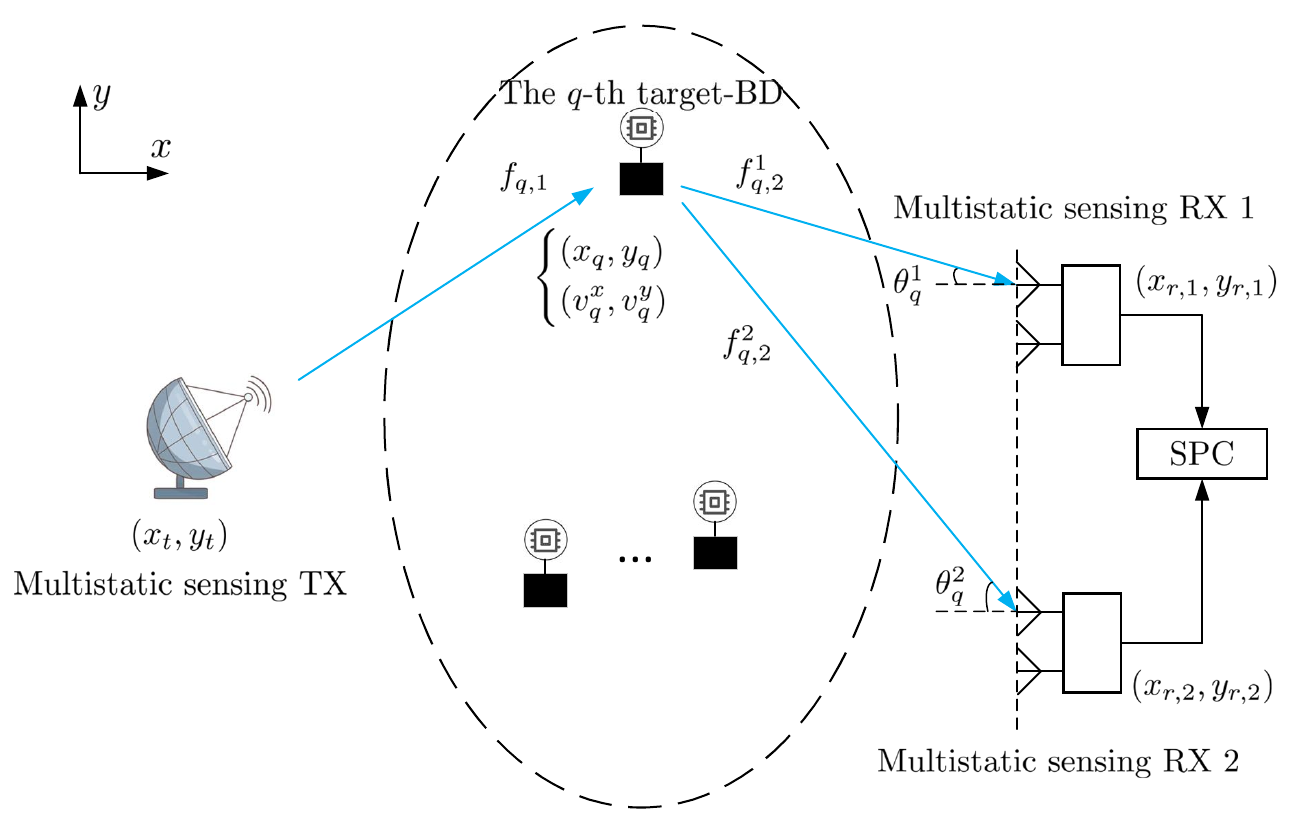}
	\caption{R-ISABC system model.}
	\label{fig:system-model}
\end{figure*}

The rest of this paper is organized as follows. 
In Section \ref{sec:system model}, we introduce the R-ISABC system model, derive the received signal model, and obtain explicit third-order tensor models.
Then, in Section \ref{sec:jpebsd}, we design the CPD scheme and propose the joint parameter estimation and BD symbol detection algorithm, and in Section \ref{sec:crb}, we derive the CRLB. 
Finally, simulation results are presented in Section \ref{sec:simulation}, and conclusions are drawn in Section \ref{sec:conclu}.

\textit{Notations}: 
Scalars, column vectors, matrices, and tensors are denoted by lowercase, lowercase boldface, uppercase boldface, and calligraphic uppercase boldface letters, respectively. 
The blackboard bold letters $\mathbb{R}$ and $\mathbb{C}$ denote the real number field and the complex number field, respectively.
$(\cdot)^{\mathrm{T}}$, $(\cdot)^*$, $(\cdot)^{\mathrm{H}}$, $(\cdot)^{-1}$, and $(\cdot)^{\dagger}$ represent the transpose, conjugate, conjugate transpose, inverse, and left inverse operations, respectively.
$\lceil\cdot\rceil$, $\lfloor\cdot\rfloor$, $|\cdot|$, $\|\cdot\|_2$, $\mathcal{R}\{\cdot\}$, $\mathcal{I}\{\cdot\}$, $\circ$, $\otimes$, $\circledcirc$, and $\oslash$ represent the rounding up, rounding down, modulus, $l_2$ norm, real part extraction, imaginary part extraction, outer product, Kronecker product, Hadamard product, and element‑wise division operations, respectively.
$\textrm{vec}(\cdot)$ and $\textrm{vec}^{-1}(\cdot)$ represent the vectorization and matrixization operations, respectively.
$rank(\mathbf{X})$ represents the rank of the matrix $\mathbf{X}$.
$\mathbf{0}_N$, $\mathbf{1}_N$, and $\mathbf{I}_N$ represent the $N \times 1$ all‑zeros vector, the $N \times 1$ all‑ones vector, and the $N \times N$ identity matrix, respectively.  
Matlab operation notations will be used for the vector and matrix.
For example, $\mathbf{X}(i_1:i_2,j)$ denotes the vector consisting of the entries from row $i_1$ to row $i_2$ in the $j$-th column of $\mathbf{X}$.
Besides, $\mathbf{x}^{(i)}=\mathbf{x}(1:i)$ and $\mathbf{X}^{(i)}=\mathbf{X}(1:i,:)$.
$x \sim \mathcal{CN}(\mu,\sigma^2)$ represents that the variable $x$ obeys a circularly symmetric complex Gaussian (CSCG) distribution with mean $\mu$ and variance $\sigma^2$.
Main system and channel parameters adopted in this paper are summarized in Table \ref{tab:system-channel}, and main signal variables used in this paper are summarized in Table \ref{tab:signal}
\begin{table}[htb] 
	\renewcommand{\arraystretch}{1.2}
	\centering
	\caption{Main System and Channel Parameters}
	\label{tab:system-channel}
	\begin{tabular}{|c|c|}
		\hline
		Variable                                                            & Description                                                                                                                        \\ \hline
		$(x_q,y_q)$                                                         & Position of the $q$-th target-BD                                                                                                   \\ \hline
		$\mathbf{v}_q=[v_q^x,v_q^y]^{\mathrm{T}}$                           & Velocity of the $q$-th target-BD                                                                                                   \\ \hline
		$M_i$                                                               & Antenna number of the RX $i$                                                                                                       \\ \hline
		$f_c$                                                               & Radar carrier frequency                                                                                                            \\ \hline
		$T_r$                                                               & Radar baseband signal period                                                                                                       \\ \hline
		$T_{c}$                                                             & Parameter coherence time                                                                                                           \\ \hline
		$T_b$                                                               & BD symbol period                                                                                                                   \\ \hline
		$T_s$                                                               & Sampling interval                                                                                                                  \\ \hline
		$K$                                                                 & Number of radar periods                                                                                                            \\ \hline
		$L$                                                                 & Number of BD symbols within each radar period                                                                                      \\ \hline
		$N_s$                                                               & Number of samples within each BD symbol                                                                                            \\ \hline
		$N_i$                                                               & Truncation length within each BD symbol period                                                                                     \\ \hline
		$f_{q,1}$                                                           & \begin{tabular}[c]{@{}c@{}}Doppler frequency of the link \\ between the TX and the $q$-th target-BD\end{tabular}                   \\ \hline
		$f_{q,2}^i$                                                         & \begin{tabular}[c]{@{}c@{}}Doppler frequency of the link \\ between the $q$-th target-BD and the RX $i$\end{tabular}               \\ \hline
		$f_{q}^i $                                                          & $f_{q}^i = f_{q,1}+ f_{q,2}^i$                                                                                                     \\ \hline
		$\theta_q^i$                                                        & \begin{tabular}[c]{@{}c@{}}AoA associated with the link \\ between the $q$-th target-BD and the RX $i$\end{tabular}                \\ \hline
		$\beta_q^b$                                                         & Reflection coefficient of the $q$-th BD's antenna                                                                                  \\ \hline
		$\beta_q^u$                                                         & \begin{tabular}[c]{@{}c@{}}Reflection coefficient of the physical \\ surface of the $q$-th target-BD\end{tabular}                  \\ \hline
		$\beta_q^r$                                                         & $\beta_q^u/\beta_q^b$                                                                                                              \\ \hline
		$\tau_q^i$                                                          & \begin{tabular}[c]{@{}c@{}}Transmission delay associated with the link \\ between the $q$-th target-BD and the RX $i$\end{tabular} \\ \hline
		$\{J_1, J_2\}$                                                      & \begin{tabular}[c]{@{}c@{}}Selected spatial smoothing parameters \\ satisfying $J_1 + J_2 = M_i+1$\end{tabular}                    \\ \hline
		$\hat{\theta}_{q}^i$                                                & Estimate of $\theta_{q}^i$                                                                                                         \\ \hline
		$\hat{f}_{q,0}^i$                                                   & Coarse estimate of $f_q^i$                                                                                                         \\ \hline
		$\hat{f}_{q}^i$                                                     & Estimate of $f_{q}^i$                                                                                                              \\ \hline
		$\hat{\alpha}_{q,k,l}$                                              & Estimate of ${\alpha}_{q,k,l}$                                                                                                     \\ \hline
		$\{\hat{\delta}^i_{2,q,l},\hat{\beta}_q^r,\hat{\sigma}^2_{i,q,l}\}$ & Estimates of $\{\delta^i_{2,q,l},\beta_q^r,\sigma^2_{i,q,l}\}$                                                                     \\ \hline
	\end{tabular}
\end{table}
\begin{table}[htb] 
	\renewcommand{\arraystretch}{1.2}
	\centering
	\caption{Main Signal Variables}
	\label{tab:signal}
			\begin{tabular}{|c|c|}
				\hline
				Variable                                                                                      & Description                                                                                                                                                                                            \\ \hline
				$s(t)$                                                                                        & Emitted radar signal                                                                                                                                                                                   \\ \hline
				$s^r_q(t)$                                                                                    & Radar signal hitting the $q$-th target-BD                                                                                                                                                              \\ \hline
				$s_q(t)$                                                                                      & $s_q(t)=h_q^{\prime} s(t - \tau^{\prime}_{q})$                                                                                                                                                         \\ \hline
				$\alpha_{q,k,l}$                                                                              & \begin{tabular}[c]{@{}c@{}}The $l$-th symbol transmitted by the $q$-th BD \\ during the $k$-th radar period\end{tabular}                                                                               \\ \hline
				$b_q(t)$                                                                                      & Backscattered signal of the $q$-th BD                                                                                                                                                                  \\ \hline
				$\mathbf{a}\left( \theta^i_{q}\right) $                                                       & Array steering vector of the $q$-th BD at the RX $i$                                                                                                                                                   \\ \hline
				$\mathbf{y}^{i}(t)$                                                                           & Received noise-free signal at the RX $i$                                                                                                                                                               \\ \hline
				$\mathbf{y}^{i}_{k,l,n_s}$                                                                    & \begin{tabular}[c]{@{}c@{}}Sampled $n_s$-th vector in the $l$-th BD \\ symbol during the $k$-th radar period\\ ($\mathbf{y}^{i}_{k,l,n_s}=\mathbf{y}^i(t)|_{t=kT_{r}+lT_{b}+n_{s}T_{s}}$)\end{tabular} \\ \hline
				$ {x}^i_{q,k,l,n_s}$                                                                          & \begin{tabular}[c]{@{}c@{}}Coupling term composed of the equivalent \\ BD symbol and the inter-symbol Doppler shift\end{tabular}                                                                       \\ \hline
				${c}^i_{q,k,l,n_s}$                                                                           & \begin{tabular}[c]{@{}c@{}}Coupling term consisting of the incident \\ radar signal and the intra-symbol Doppler shift\end{tabular}                                                                    \\ \hline
				${y}^i_{k,l,n_s}$                                                                             & \begin{tabular}[c]{@{}c@{}}Received discrete signal at the reference antenna\\  (the first element of $\mathbf{y}^i_{k,l,n_s}$)\end{tabular}                                                           \\ \hline
				$z^i_{k,l,n}$                                                                                 & \begin{tabular}[c]{@{}c@{}}The sample obtained by the truncation\\  operation in the $l$-th BD symbol period during\\  the $k$-th radar period at the reference antenna\end{tabular}                   \\ \hline
				$\boldsymbol{\mathcal{Y}}^{i}_{l}$                                                            & Constructed third-order tensor                                                                                                                                                                         \\ \hline
				$\mathbf{x}^i_{q,l}$                                                                          & The $k$-th entry is $\left( \alpha_{q,k,l}+\beta_q^r\right) \varphi_{q,k,l}^{i}$                                                                                                                       \\ \hline
				$\mathbf{c}^i_{q,l}$                                                                          & The $n$-th element is $c_{q,l,n+N^i_{q_2}}^i$                                                                                                                                                          \\ \hline
				$\{\boldsymbol{\mathcal{Y}}^{i}_{l},\mathbf{A}^{i}, \mathbf{X}^{i}_{l}, \mathbf{C}^{i}_{l}\}$ & Three factor matrices of $\boldsymbol{\mathcal{Y}}^{i}_{l}$                                                                                                                                            \\ \hline
				$\{\hat{\mathbf{A}}^i_l,\hat{\mathbf{X}}^{i}_{l},\hat{\mathbf{C}}^{i}_{l}\}$                  & Estimated three factor matrices                                                                                                                                                                        \\ \hline
				$\tilde{\boldsymbol{\alpha}}_{q,l}$                                                           & \begin{tabular}[c]{@{}c@{}}Equivalent BD symbol vector\\ (the $k$-th element is $\alpha_{q,k,l}+\beta_q^r$)\end{tabular}                                                                               \\ \hline
			\end{tabular}
\end{table}

\section{System Model}
\label{sec:system model}
In this section, we outline the R-ISABC system, derive the waveforms of BDs, characterize the received signal models at two RXs, and obtain explicit third-order tensor models.

\subsection{System Overview}
The R-ISABC system can be regarded as an integration of a multistatic sensing system and a BC-based target identification system. 
Without loss of generality, we consider a two-dimensional (2D) Cartesian coordinate system, and we assume the multistatic sensing system consists of one TX and two RXs.
Thus, as depicted in Fig. \ref{fig:system-model}, the R-ISABC system comprises a multistatic sensing TX, $Q$ moving target-BDs, and two spatially separated RXs linked to an SPC.
We define the set $\mathbb{Q}$ and the set $\mathbb{I}$ as $\mathbb{Q}=\{1,2,\dots,Q\}$ and $\mathbb{I}=\{1,2\}$.
The TX and each BD are equipped with a single antenna, and the RX $i$, $\forall i \in \mathbb{I}$, is equipped with a uniform linear array (ULA) with $M_i$ antennas\footnote[1]
{This work can be directly extended to the system with more RXs and more complex arrays such as uniform planar arrays in a three-dimensional (3D) coordinate.}.
Here, the multi-antenna technique is adopted at two RXs to enhance the spatial resolution, estimate the AoAs and acquire spatial information of target-BDs, which can assist in positioning and velocity estimation. 
Besides, the position coordinates of the TX, the $q$-th target-BD, $\forall q\in \mathbb{Q}$, and the RX $i$ are represented by $(x_t,y_t)$, $(x_q,y_q)$, and $(x_{r,i},y_{r,i})$, respectively.
The velocity $\mathbf{v}_q$ of the $q$-th target-BD is represented by $\mathbf{v}_q=[v_q^x,v_q^y]^{\mathrm{T}}$, where $v_q^x$ and $v_q^y$ are velocity components along the $x$-axis and $y$-axis, respectively.

The TX emits a periodic radar signal, and BDs harness incident radar signals to harvest energy and transmit their information.
The transmitted information consists of two parts: targets’ identity information such as identity codes, and some other important information such as sensor-collected data.
Upon receiving the signals by two RXs, the SPC concurrently performs position and velocity estimation for multiple moving targets and symbol detection for multiple BDs.
Based on the detected BD symbols, the SPC identifies these targets and acquires other important information.
Throughout the entire process, the SPC does not require knowledge of the exact radar waveform, and only needs to know the radar carrier frequency $f_c$ and the baseband signal period $T_r$.
Specifically, as illustrated in Fig.~\ref{fig:system-model}, when the TX and RXs operate cooperatively (i.e., an active multistatic radar), the SPC can directly acquire the knowledge of $f_c$ and $T_r$. 
In contrast, when the TX and RXs are non-cooperative (i.e., a passive multistatic radar), the SPC can obtain $f_c$ and $T_r$ by analyzing the received signal on the reference channel.
For example, the received signal on the reference channel can first be denoised, after which spectral analysis can be applied to estimate $f_c$, and periodicity analysis can be employed to estimate $T_r$ \cite{re:passive-radar-book-2022}.

\subsection{Transmitted Waveforms of BDs}
\label{sec:2-bd}
We define a parameter coherence time denoted by $T_{c}$ that contains $K$ radar baseband signal periods, i.e., $T_c=KT_r$.
Consistent with most ISAC studies focusing on mobile scenarios \cite{re:v2x-prebeam-2021,re:dl-pre-2024}, we assume that the AoAs and Doppler frequencies of target-BDs, as well as the channel fading coefficients remain invariant within a parameter coherence time $T_{c}$.
To facilitate comprehension, baseband signal models are employed in the following theoretical derivations.

\subsubsection{Incident radar signals}
\label{sec:ceshi}
Let $s(t)$ represent the radar signal emitted by the TX and $s^r_q(t)$ denote the radar signal hitting the $q$-th target-BD.
According to extensive literature on bistatic and multistatic radar sensing \cite{re:bistatic-radar-2005,re:multistatic-radar-2018,re:isac-channel-2021,re:isac-channel-2024}, signal components undergoing three or more reflections typically experience more significant fading and are commonly treated as part of the noise.
Therefore, the channel between the TX and the target-BD, as well as the channel between the target-BD and each RX, is modeled as a single-path channel.
Then, $s^r_q(t)$ can be written as
\begin{align}
	s^r_q(t) = h_q^{\prime} s(t - \tau^{\prime}_{q}) e^{j 2 \pi f_{q,1} t}=s_q(t) e^{j 2 \pi f_{q,1} t},
	\label{eq:incident-signal-1}
\end{align}       
where $h_q^{\prime}$, $\tau^{\prime}_{q}$, and $f_{q,1}$ denote the channel fading coefficient, delay, and Doppler frequency of the link between the TX and the $q$-th target-BD, respectively.
In \eqref{eq:incident-signal-1}, $s_q(t)=h_q^{\prime} s(t - \tau^{\prime}_{q})$.
Notice that, within a parameter coherence time $T_c$, $s_q(t)$ also exhibits periodicity with a period of $T_r$.
Besides, the Doppler frequency $f_{q,1}$ is expressed as
\begin{align}
	f_{q,1}=\frac{f_c}{c} \times \frac{(x_q-x_{t})v_q^x+(y_{q}-y_{t})v_q^y}{\sqrt{(x_q-x_{t})^2+(y_{q}-y_{t})^2}},
	\label{eq:velocity} 
\end{align}
where $c$ is the speed of light.

\subsubsection{Backscattered signals of BDs}
\begin{figure}[htb]
	\centering
	\includegraphics[height=5cm,width=6cm]{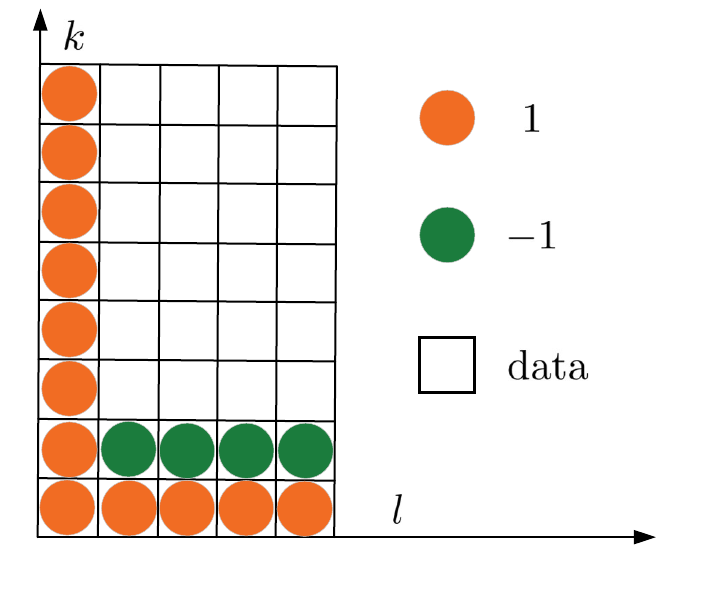}
	\caption{Symbol matrix structure for the BD.}
	\label{fig:data}
\end{figure}

BDs modulate their information over the incident radar signal $s^r_q(t)$ through switching their antenna load impedances.
For each $q \in \mathbb{Q}$, let $b_q(t)$ represent the waveform transmitted by the $q$-th BD, which comprises $L$ BD symbols within each radar period $T_r$, such that the BD symbol period $T_{b}$ satisfies $T_{b}=T_{r}/L$.
During a parameter coherence time $T_{c}$, the $q$-th BD transmits a total of $KL$ symbols. 
For the convenience of the subsequent derivation, these $KL$ symbols are expressed as a symbol matrix of size $K \times L$.
As illustrated in Fig. \ref{fig:data}, the symbol matrix consists of two parts: pilot symbols and data symbols.
Let $\alpha_{q,k,l}$ denote the $l$-th symbol transmitted by the $q$-th BD during the $k$-th radar period, where $k=0,1,\dots,K-1$ and $l=0,1,\dots,L-1$.
Then, the symbol arrangement $\alpha_{q,k,l}$ of the symbol matrix is formulated by
\begin{equation}
	\alpha_{q,k,l}=
	\left\{
	\begin{aligned}
		&1 \,\textrm{(known pilot)}, &k=0 \,\,\textrm{or}\,\, l=0,\\
		&-1 \, \textrm{(known pilot)}, &k=1, l\neq 0 ,     \\
		&\alpha_{q,k,l}^{d},  &otherwise,
	\end{aligned}
	\right.
\end{equation}
where $\alpha_{q,k,l}^{d}$ denotes 
the data symbol.
Here, BPSK modulation is adopted, implying $\alpha^{d}_{q,k,l} \in \{1,-1\}$.

Furthermore, to eliminate the ISI resulting from different transmission delays of multiple backscattered signals, we adopt a zero-padded BD symbol pattern.
Specifically, within each BD symbol period $[0,T_b)$, the $q$-th BD conveys its information by selecting an appropriate antenna load impedance (corresponding to symbol ‘$-1$’ or symbol ‘1’) to reflect the incident radar signal over the interval $[0,T_e)$, where $T_e$ denotes the effective symbol duration.
In the interval $[T_e,T_b)$, the $q$-th BD enters an absorptive mode, where it absorbs the incident radar signal. 
This can be equivalently interpreted as the transmission of symbol ‘0’, thus achieving the zero-padded BD symbol pattern.
Then, $b_q(t)$ can be expressed as
\begin{align}
	b_q(t)= \sum_{k=0}^{K-1} \sum_{l=0}^{L-1} \alpha_{q,k,l}
	\Pi \left( \frac{t-kT_{r}-lT_{b}}{T_e}\right).
	\label{eq:bd-symbol}
\end{align}
In \eqref{eq:bd-symbol}, $\Pi(\cdot)$ denotes the unit rectangular window, which equals one over the interval $[0,1)$ and zero otherwise.

\subsection{Received Signal Models at Two RXs}
The received signal at the RX $i$ comprises two components: the direct-link radar signal and the backscattered signals from multiple target-BDs.

\subsubsection{Direct-link radar signal}

In bistatic and multistatic radar sensing systems, the direct-link radar signal suppression is a classical problem, and numerous mature suppression techniques have been developed (e.g., Chapter 4 of \cite{re:passive-radar-book-2022}). 
Considering that the core of our work is to introduce the BC system for target identification and to design the joint parameter estimation and BD symbol detection framework in the R-ISABC system, we assume that the direct-link radar signal has been suppressed using existing techniques such as space-time adaptive filtering, and that the residual is treated as part of the noise.
Moreover, following the literature on bistatic and multistatic radar sensing \cite{re:bistatic-radar-2005,re:multistatic-radar-2018,re:isac-channel-2021,re:isac-channel-2024}, the channel between the TX and the RX $i$ can be modeled as a linear time-invariant channel.
Then, similar to $s_q(t)$ in \eqref{eq:incident-signal-1}, within a parameter coherence time $T_c$, the received direct-link radar signal at each antenna is a zero-Doppler periodic signal with a period of $T_r$. 
Therefore, it can also be suppressed using commonly employed Doppler filtering techniques (eg., Chapter 5 of \cite{re:book-radar-2005}), or it can be estimated and suppressed leveraging the periodicity.

\subsubsection{Backscattered signals from target-BDs}
There are usually two components in the backscattered signals from target-BDs, i.e., the backscattered component from the BD antennas, and the reflected component from the physical surfaces of target-BDs, where the latter is frequently disregarded in existing ISABC works \cite{re:r-isabc-2015,re:r-isabc-2023-1,re:r-isabc-2023-2,re:r-isabc-2024,re:isabc-xinyueshijie-2024,re:isabc-yuanming-performance-2024,re:isabc-zongyao-bisac-2024}. 
However, the experimental evidence in \cite{re:2013study} has indicated that it is possible for the latter to be stronger than the former, depending on the incident angle of the sensing signal.
Therefore, we simultaneously consider the backscattered component from the BD antennas and the reflected component from the physical surfaces of target-BDs.

As stated in Section \ref{sec:ceshi}, the channel between the target-BD and the RX $i$ is modeled as a single-path channel.
Then, the received noise-free backscattered signal $\mathbf{y}^{i,b}(t)$ from the BD antennas at the RX $i$ can be written as
\begin{align}
	\mathbf{y}^{i,b}(t)
	= \sum_{q=1}^{Q}  \tilde{h}_q^i \beta_q^b s^r_q\left( t-\tau_q^i\right) b_q\left( t-\tau_q^i\right) e^{j 2\pi f_{q,2}^i t}\mathbf{a}\left( \theta^i_q\right) ,		
	\label{eq:received-signal-bd-1}
\end{align}
where $\tilde{h}_q^i$, $\tau_q^i$, $f_{q,2}^i$, and $\theta_q^i \in \left( -\frac{\pi}{2},\frac{\pi}{2}\right]$ are the channel fading coefficient, the transmission delay, the Doppler frequency, and the AoA associated with the link between the $q$-th target-BD and the RX $i$.
In \eqref{eq:received-signal-bd-1}, $\beta^b_q$ denotes the reflection coefficient of the $q$-th BD antenna, and $\mathbf{a}\left( \theta^i_{q}\right) $ represents the array steering vector.
The $m_i$-th element of $\mathbf{a}\left( \theta^i_{q}\right) $ is given by $ e^{j2\pi \sin{\theta_{q}^i} m_i d/\lambda}$, where $d$ and $\lambda$ represent the spacing between adjacent antennas of the ULA and the wavelength of the radar RF signal, respectively.
Without loss of generality, we consider $d=\frac{\lambda}{2}$.
Besides, the specifical expression of $f_{q,2}^{i}$ is given by 
\begin{align}
	f_{q,2}^{i} =\frac{f_c}{c} \times
	\frac{(x_{r,i}-x_q)v_q^x+(y_{r,i}-y_{q})v_q^y}{\sqrt{(x_{r,i}-x_q)^2+(y_{r,i}-y_{q})^2}}.
	\label{eq:total-velocity}
\end{align}

Given that the $q$-th BD is affixed to the $q$-th target's surface, each target possesses the same channel parameters $\{\tilde{h}_q^i,\tau_q^i,f_{q,2}^i,\theta_q^i\}$ as the corresponding BD.
Then, the received noise-free reflected signal $\mathbf{y}^{i,u}(t)$ from the physical surfaces of target-BDs at the RX $i$ can be expressed as
\begin{align}
	\mathbf{y}^{i,u}(t)
	= \sum_{q=1}^{Q} \tilde{h}_q^i \beta_q^u s^r_q\left( t-\tau_q^i\right) e^{j 2\pi f_{q,2}^i t}\mathbf{a}\left( \theta^i_q\right) ,		
	\label{eq:received-signal-target}
\end{align}
where $\beta_q^u$ is the corresponding reflection coefficient.
Therefore, the received noise-free signal $\mathbf{y}^{i}(t)$ at the RX $i$ can be given by
\begin{align}
	&\mathbf{y}^i(t)=	\mathbf{y}^{i,b}(t)+	\mathbf{y}^{i,u}(t) 
	\notag \\
	&
	= \sum_{q=1}^{Q}\left( \beta_q^bb_q\left( t-\tau_q^i\right) +\beta_q^u\right) \tilde{h}_q^i  s^r_q\left( t-\tau_q^i\right) e^{j 2\pi f_{q,2}^i t}\mathbf{a}\left( \theta^i_q\right) 
	\notag \\	&
	=\sum_{q=1}^{Q} {h}_q^i  \left( b_q\left( t-\tau_q^i\right) +\beta_q^r\right)  s_q\left( t-\tau_q^i\right)  e^{j 2\pi f_q^i t}\mathbf{a}\left( \theta^i_q\right) ,	
	\label{eq:received-signal-all}
\end{align}
where ${h}_q^i  = \tilde{h}_q^ie^{-j2\pi f_{q,1}\tau_q^i}\beta_q^b $, $\beta_q^r=\beta_q^u/\beta_q^b$, and $f_{q}^i = f_{q,1}+ f_{q,2}^i$.

\subsubsection{Received discrete signals}
The signal $\mathbf{y}^{i}(t)$ is uniformly sampled with an interval of $T_{s}$.
Then, let $N_s$ represent the number of samples within one BD symbol period given by $N_s=\lfloor T_{b}/T_s \rfloor$.
Subsequently, in \eqref{eq:received-signal-all}, we define $\tilde{x}^i_q(t)=b_q(t-\tau_q^i)+\beta_q^r$, $\tilde{c}_q^i(t)={h}_q^i s_q(t-\tau_q^i)$, and $\iota_q^i(t)=e^{j 2\pi f_q^i t}$.
Then, let $\mathbf{y}^{i}_{k,l,n_s}=\mathbf{y}^i(t)|_{t=kT_{r}+lT_{b}+n_{s}T_{s}}$ denote the sampled $n_s$-th vector in the $l$-th BD symbol during the $k$-th radar period, where $k=0,1,\dots,K-1$, $l=0,1,\dots,L-1$, and $n_s=0,1,\dots,N_s-1$.
Further, we have
\begin{align}
	\mathbf{y}^{i}_{k,l,n_s} =\sum_{q=1}^{Q}\tilde{x}^i_{q,k,l,n_s}\tilde{c}^i_{q,k,l,n_s}\iota_{q,k,l,n_s}^i\mathbf{a}\left( \theta^i_q\right),
	\label{eq:2-12}
\end{align}
where $\tilde{x}^i_{q,k,l,n_s}=\tilde{x}^i_q(t)|_{t=kT_{r}+lT_{b}+n_{s}T_{s}}$, $\tilde{c}_{q,k,l,n_s}^i=\tilde{c}_q^i(t)|_{t=kT_{r}+lT_{b}+n_{s}T_{s}}$, and $\iota_{q,k,l,n_s}^i=\iota_q^i(t)|_{t=kT_{r}+lT_{b}+n_{s}T_{s}}$.
Next, let $\varphi_{q,k,l}^{i}$ denote the inter-symbol Doppler shift item expressed as $\varphi_{q,k,l}^{i}=\iota_{q,k,l,0}^i$, and let $\phi_{q,n_s}^{i}$ represent the intra-symbol Doppler shift term given by $\phi_{q,n_s}^{i}=\iota_{q,0,0,n_s}^i$.
Subsequently, by defining ${x}^i_{q,k,l,n_s}=\tilde{x}^i_{q,k,l,n_s}\varphi_{q,k,l}^{i}$ and ${c}^i_{q,k,l,n_s}=\tilde{c}^i_{q,k,l,n_s}\phi_{q,n_s}^{i}$, $\mathbf{y}^{i}_{k,l,n_s}$ can be rewritten as
\begin{align}
	\mathbf{y}^{i}_{k,l,n_s}=\sum_{q=1}^{Q}\mathbf{a}\left( \theta^i_q\right) \times {x}^i_{q,k,l,n_s} \times {c}^i_{q,k,l,n_s} .
	\label{eq:13}
\end{align}
In the formulated discrete signal model \eqref{eq:13}, $\mathbf{a}\left( \theta^i_q\right) $ is the steering vector term, $ {x}^i_{q,k,l,n_s}$ denotes the coupling term composed of the equivalent BD symbol and the inter-symbol Doppler shift, and ${c}^i_{q,k,l,n_s}$ represents the coupling term consisting of the incident radar signal and the intra-symbol Doppler shift.

\subsection{Reformulated Third-Order Tensor Models}
\label{sec:third-tensor}
In this subsection, by leveraging the periodicity of the emitted radar signal, combining the zero-padded BD symbol pattern with the truncation operation, and rearranging the sampled signals, we effectively eliminate the ISI and reformulate the discrete signal model \eqref{eq:13} into explicit third-order tensor models.

\begin{figure}[htb]
	\centering
	\includegraphics[height=8.5cm,width=9.3cm]{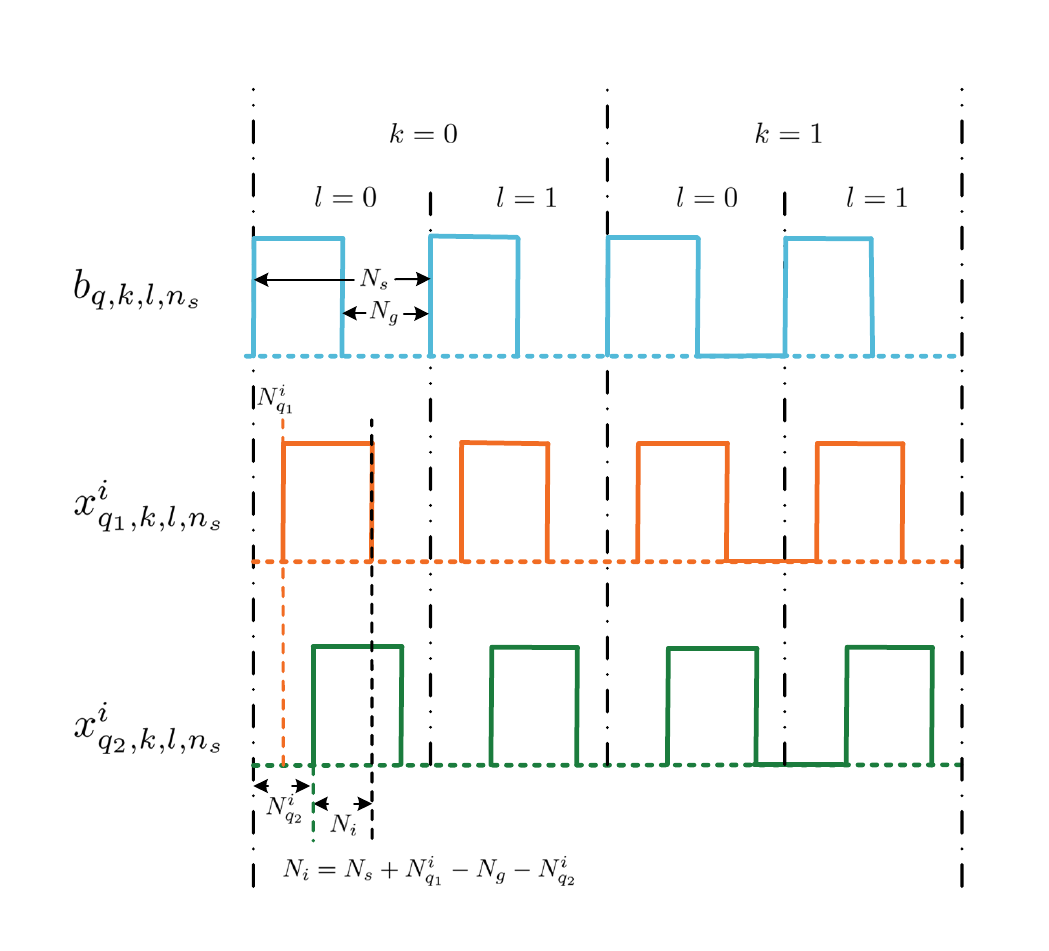}
	\caption{Signal structures for $b_{q,k,l,n_s}$, $x^i_{q_1,k,l,n_s}$, $x^i_{q_2,k,l,n_s}$, where $K=2$, $L=2$, $q_1=\mathop{\arg\min}\limits_{q\in \mathbb{Q}} N_q^i$, and $q_2 = \mathop{\arg\max}\limits_{q \in \mathbb{Q}} N^i_q$.}
	\label{fig:trun}
\end{figure}

In \eqref{eq:13}, we first analyze the structural property of $x_{q,k,l,n_s}$, and utilize the zero-padded BD symbol pattern to eliminate the ISI.
We define $b_{q,k,l,n_s}=b_q(t)|_{t=kT_{r}+lT_{b}+n_{s}T_{s}}$, and based on \eqref{eq:bd-symbol}, we have
\begin{equation}
	b_{q,k,l,n_{s}}=
	\left\{
	\begin{aligned}
		&
		\alpha_{q,k,l},& 0\leq n_s\leq N_s-N_g-1, \\
		&0, &N_s-N_g \leq n_{s} \leq N_{s}-1,
	\end{aligned}
	\right.
	\label{eq:bd-effect-symbol-new}
\end{equation}
where $N_g=\left\lfloor\frac{T_b-T_e}{T_s} \right \rfloor$ denotes the length of the equivalent symbol ‘0’ in \eqref{eq:bd-symbol}.
In \eqref{eq:received-signal-all}, we define the discrete delay index $N^i_q$ as $N^i_q=\left\lceil \frac{\tau^i_{q}}{T_s}\right\rceil$.
Let $N^i_{q_1}=\min\limits_{q\in \mathbb{Q}} N^i_q$ and $N^i_{q_2}=\max\limits_{q\in \mathbb{Q}} N^i_q$ denote the minimum and maximum discrete delay indices.
As illustrated in Fig. \ref{fig:trun}, $N_g$ needs to satisfy $N_g\geq \max\limits_{i\in \mathbb{I}} N^i_{q_2}$ to eliminate the ISI.
Furthermore, according to the composition of $x_{q,k,l,n_s}^i$, we can derive the expression \eqref{eq:bd-effect-symbol}.
\begin{figure*}[htp]
	\begin{equation}
		x_{q,k,l,n_s}=
		\left\{
		\begin{aligned}
			&
			\left( \alpha_{q,k,l}+\beta_q^r\right) \varphi_{q,k,l}^{i}
			,&N_{q}^i \leq n_{s} \leq N_{s}-N_g+N_{q}^i-1, \\
			&
			\beta_q^r\varphi_{q,k,l}^{i},& n_s\leq N_{q}^i-1\,\,\textrm{or}\,\,n_s\geq N_{s}-N_g+N_{q}^i.
		\end{aligned}
		\right.
		\label{eq:bd-effect-symbol}
	\end{equation}
	{\noindent} \rule[0pt]{18cm}{0.05em}
\end{figure*}
Then, in \eqref{eq:13}, we analyze the structural property of ${c}_{q,k,l,n_s}^i$
Since $s_q(t)$ exhibits periodicity with a period of $T_r$, $\tilde{c}_q^i(t)={h}_q^i s_q(t-\tau_q^i)$ is a periodic signal with a period of $T_{r}$.
Then, for each $l\in \{0,1,\dots,L-1\}$ and $n_s \in \{0,1,\dots,N_s-1\}$, we have $\tilde{c}_{q,0,l,n_s}^i =\dots= \tilde{c}_{q,K-1,l,n_s}^i$.
Given that ${c}_{q,k,l,n_s}^i = \tilde{c}_{q,k,l,n_s}^i \phi_{q,n_s}^{i}$, we can derive
\begin{align}
	{c}_{q,0,l,n_s}^i = \dots = {c}_{q,K-1,l,n_s}^i.
	\label{eq:19}
\end{align}
Thus, for each $k \in \{0,1,\dots,K-1\}$, we denote ${c}_{q,k,l,n_s}^i$ as ${c}_{q,l,n_s}^i$.

Next, as illustrated in Fig. \ref{fig:trun}, we perform the truncation operation within each BD symbol period.
During each BD symbol period, we extract a segment of length $N_i$ beginning at the index $n_s = N^i_{q_2}$, where $N_i=N_s+N^i_{q_1}-N_g-N^i_{q_2}$.
For ease of derivation, in \eqref{eq:13}, we temporarily disregard the spatial dimension of $\mathbf{y}^i_{k,l,n_s}$, and define ${y}^i_{k,l,n_s}$ as the received discrete signal at the reference antenna (the first element of $\mathbf{y}^i_{k,l,n_s}$).
Then, we define $z^i_{k,l,n}$ as the $n$-th sample obtained by the truncation operation in the $l$-th BD symbol period during the $k$-th radar period at the reference antenna with $n=0,1,\dots,N_i-1$.
Combining \eqref{eq:bd-effect-symbol} and \eqref{eq:19}, we have
\begin{align}
	z^i_{k,l,n}={y}^{i}_{k,l,n+N^i_{q_2}}=\sum_{q=1}^{Q}
	\left( \alpha_{q,k,l}+\beta_q^r\right) \varphi_{q,k,l}^{i}\times c_{q,l,n+N^i_{q_2}}^i.
	\label{eq:14}
\end{align}
Subsequently, the truncated $N_i$ samples of the $l$-th BD symbol within each radar period are rearranged into the matrix $\mathbf{Y}_{l}^i \in \mathbb{C}^{K \times N_i}$, which is expressed as
\begin{equation}
	\mathbf{Y}^i_{l}= 
	\begin{bmatrix}
		z^i_{0,l,0} & z^i_{0,l,0} & \cdots & z^i_{0,l,N_i-1} \\
		\vdots & \vdots & \vdots & \vdots \\
		z^i_{K-1,l,0} & z^i_{K-1,l,0} & \cdots & z^i_{K-1,l,N_i-1}
	\end{bmatrix}.
	\label{eq:Yil}
\end{equation}

According to \eqref{eq:14} and \eqref{eq:Yil}, we define the vector $\mathbf{x}^i_{q,l} \in \mathbb{C}^{K \times 1}$, whose $k$-th entry is given by $\left( \alpha_{q,k,l}+\beta_q^r\right) \varphi_{q,k,l}^{i}$ with $k=0,1,\dots,K-1$.
Similarly, we introduce the vector $\mathbf{c}^i_{q,l} \in \mathbb{C}^{N_i \times 1}$, whose $n$-th element is expressed as $c_{q,l,n+N^i_{q_2}}^i$ with $n=0,1,\dots,N_i-1$.
Then, $\mathbf{Y}_{l}^i$ can be rewritten as
\begin{align}
	\mathbf{Y}_{l}^i=\sum_{q=1}^{Q}\mathbf{x}^i_{q,l} \circ \mathbf{c}^i_{q,l}.
	\label{eq:Yil_re}
\end{align}
Then, by combining the spatial dimension $\mathbf{a}\left( \theta_q^i\right)$ in \eqref{eq:13}, a third-order tensor $\boldsymbol{\mathcal{Y}}^{i}_{l} \in \mathbb{C}^{K \times N_i \times M_i }$ can be expressed as
\begin{align}
	\boldsymbol{\mathcal{Y}}^{i}_{l}
	=\sum_{q=1}^{Q}    \mathbf{a}\left( \theta_q^i\right)
	\circ \mathbf{x}^i_{q,l} \circ \mathbf{c}^i_{q,l}
	+\boldsymbol{\mathcal{W}}^{i}_{l} ,
	\label{eq:received-signal-sum-tensor-rank1-noise}
\end{align}
where $\boldsymbol{\mathcal{W}}^{i}_{l} \in \mathbb{C}^{K \times N_i \times M_i}$ represents the CSCG noise tensor.

\begin{remark}
	The proposed R-ISABC system can be viewed as an integration of a multistatic sensing system and a BC-based target identification system.
	When all the BDs do not transmit any information during all the radar periods, the signal models \eqref{eq:2-12} and \eqref{eq:13} degenerate into the conventional signal models in radar sensing systems. 
	In this case, if the SPC can further obtain the exact radar waveform $s(t)$, many classical parameter estimation methods, such as Fast Fourier Transform (FFT) \cite{re:fft-passive} and compressed sensing-based approaches \cite{re:omp-passive}, can be applied for target parameter estimation.
	However, in the R-ISABC system, BDs transmit their information, which results in the coupling between the target parameters and the BD symbols as stated by ${x}^i_{q,k,l,n_s}$ in \eqref{eq:13}.
	It means that these widely employed parameter estimation methods become ineffective, necessitating the development of novel algorithms capable of jointly performing parameter estimation and BD symbol detection. 	
\end{remark}

\section{CPD-Assisted Joint Parameter Estimation and BD Symbol Detection}
\label{sec:jpebsd}

In this section, based on the reformulated third-order tensor model \eqref{eq:received-signal-sum-tensor-rank1-noise}, we design an SVD- and EVD-based CPD scheme.
Subsequently, we propose a joint parameter estimation and BD symbol detection algorithm to estimate the AoAs and Doppler frequencies of targets and detect the corresponding BD symbols.
Then, we design the parameter association and link combination modules, and also derive the expressions for estimating positions and velocities of targets using the obtained AoAs and Doppler frequencies.

\subsection{CANDECOMP/PARAFAC Decomposition}
As observed from \eqref{eq:received-signal-sum-tensor-rank1-noise}, the unknown radar waveform and the intricate nonlinear coupling between unknown target parameters and BD symbols, present significant challenges in parameter estimation and BD symbol detection tasks.
Fortunately, the signal part of the tensor $\boldsymbol{\mathcal{Y}}^i_l$ exhibits a CPD form.
Specifically, a $P$th-order tensor is classified as a rank-1 tensor if it can be expressed as the outer product of $P$ non-zero vectors, and for a $P$th-order tensor with rank $Q$, CPD represents the tensor as the sum of $Q$ rank-1 tensors.
Obviously, in \eqref{eq:received-signal-sum-tensor-rank1-noise}, the signal part of $\boldsymbol{\mathcal{Y}}^i_l$ is the sum of $Q$ rank-1 tensors, and thus is a CPD form.
This observation motivates us to employ the CPD technique to facilitate parameter estimation and BD symbol detection tasks.
To be specific, three factor matrices $\left\{\mathbf{A}^i\in \mathbb{C}^{M_i \times Q},\mathbf{X}^{i}_{l}\in \mathbb{C}^{K \times Q},\mathbf{C}^{i}_{l}\in \mathbb{C}^{N_i \times Q}\right\}$ of $\boldsymbol{\mathcal{Y}}^{i}_{l}$ are defined as $\mathbf{A}^i = [\mathbf{a}\left( \theta_1^i\right),\mathbf{a}\left( \theta_2^i\right),\dots,\mathbf{a}\left( \theta_Q^i\right)]$, $\mathbf{X}^{i}_{l} = [\mathbf{x}^i_{1,l},\mathbf{x}^i_{2,l},\dots,\mathbf{x}^i_{Q,l}]$, and  $\mathbf{C}^{i}_{l}= [\mathbf{c}^i_{1,l},\mathbf{c}^i_{2,l},\dots,\mathbf{c}^i_{Q,l}]$.
Then, we estimate $\{\mathbf{A}^i,\mathbf{X}^{i}_{l},\mathbf{C}^{i}_{l}\}$ by conducting the CPD of $\boldsymbol{\mathcal{Y}}^{i}_{l}$.
Among existing CPD algorithms, the alternating least squares (ALS) algorithm \cite{re:cpd-lathauwer-2000} is the most widely employed algorithm, however, it overlooks the structural property inherent in the factor matrices, which degrades the accuracy of CPD.
Given that $\mathbf{A}^i$ is a Vandermonde matrix, inspired by the CPD method in \cite{re:lathauwer-blind-2013}, we design an SVD- and EVD-based CPD procedure to decompose $\boldsymbol{\mathcal{Y}}^{i}_{l}$.
Meanwhile, the spatial smoothing operation is also adopted to enhance the robustness of CPD, ensuring that the uniqueness condition is more readily satisfied.

In \eqref{eq:received-signal-sum-tensor-rank1-noise}, the noise term $\boldsymbol{\mathcal{W}}_l^i$ is temporarily omitted.
\textbf{For ease of exposition, in the following CPD derivations, we use $\{\boldsymbol{\mathcal{Y}},\mathbf{A}, \mathbf{X}, \mathbf{C}\}$ to denote $\{\boldsymbol{\mathcal{Y}}^{i}_{l},\mathbf{A}^{i}, \mathbf{X}^{i}_{l}, \mathbf{C}^{i}_{l}\}$.}
As stated in Theorem III.3 of \cite{re:lathauwer-blind-2013}, we first apply the spatial smoothing operation to obtain the observation matrix $\mathbf{Y}_s \in \mathbb{C}^{J_1K \times J_2N_i}$, which is given by
\begin{align}
	\mathbf{Y}_s
	=
	(\mathbf{A}^{(J_1)} \odot \mathbf{X})(\mathbf{A}^{(J_2)} \odot \mathbf{C})^{\mathrm{T}}.
	\label{eq:3-34}
\end{align}
In \eqref{eq:3-34}, $\{J_1, J_2\}$ are spatial smoothing parameters satisfying $J_1 + J_2 = M_i+1$, and the definition of this form $\mathbf{A}^{(J_1)}$ is given in the \textit{Notations}.
The details of spatial smoothing are omitted due to the space limitations.  
Then, we compute the truncated SVD of $\mathbf{Y}_s$ given by
\begin{align}
	\mathbf{Y}_s=\mathbf{U} \boldsymbol{\Sigma} \mathbf{V}^{\mathrm{H}},
	\label{eq:3-svd-2}
\end{align}
where $\mathbf{U} \in \mathbb{C}^{J_1K \times Q}$, $\boldsymbol{\Sigma} \in \mathbb{C}^{Q \times Q}$, and $\mathbf{V} \in \mathbb{C}^{J_2N_i\times Q}$.
Next, we assume that there always exists a full rank matrix $\boldsymbol{\Psi} \in \mathbb{C}^{Q \times Q}$ satisfying 
\begin{align}
&	\mathbf{A}^{(J_1)} \odot \mathbf{X}
	=\mathbf{U}\boldsymbol{\Psi}, 
		\label{eq:3-37}
	\\&
	\mathbf{A}^{(J_2)} \odot \mathbf{C}
	=\mathbf{V}^*\boldsymbol{\Sigma}  \boldsymbol{\Phi},
	\label{eq:3-38}
\end{align}
where $\boldsymbol{\Phi}=(\boldsymbol{\Psi}^{-1})^{\mathrm{T}}$.
This assumption holds true when the subsequent uniqueness condition is satisfied.
By defining $\mathbf{U}_1=\mathbf{U}(1:(J_1-1)K,:)$ and $\mathbf{U}_2=\mathbf{U}(K+1:J_1K,:)$, we have
\begin{align}
	\mathbf{A}^{(J_1-1)} \odot \mathbf{X}=\mathbf{U}_1\boldsymbol{\Psi},\quad	\overline{\mathbf{A}}^{(J_1)} \odot \mathbf{X}=\mathbf{U}_2\boldsymbol{\Psi},
	\label{eq:3-39}
\end{align}
where $\overline{\mathbf{A}}^{(J_1)}=\mathbf{A}^{(J_1)}(2:J_1,:)$.
Exploiting the Vandermonde structure property of $\mathbf{A}$, we have
\begin{align}
	(\mathbf{A}^{(J_1-1)} \odot \mathbf{X})
	\boldsymbol{\Lambda}=
	\overline{\mathbf{A}}^{(J_1)} \odot \mathbf{X},
	\label{eq:3-27}
\end{align}
where $\boldsymbol{\Lambda}=\textrm{diag}\{e^{j\pi\sin\theta^i_1},\dots,e^{j\pi\sin\theta^i_Q}\} \in  \mathbb{C}^{Q \times Q}$.
Substituting \eqref{eq:3-39} into \eqref{eq:3-27}, we can obtain $\boldsymbol{\Psi}\boldsymbol{\Lambda}\boldsymbol{\Psi}^{-1}= \mathbf{U}_1^{\dagger}\mathbf{U}_2$.
Then, we compute the EVD of $\mathbf{U}_1^{\dagger}\mathbf{U}_2$ to derive the estimate $\hat{\boldsymbol{\Psi}}$ of $\boldsymbol{\Psi}$ and the estimate $\hat{\boldsymbol{\Phi}}$ of $\boldsymbol{\Phi}$.
Since the permutation and scaling ambiguities will be explicitly considered in the estimated factor matrices, we can ignore the inherent permutation and scaling ambiguities introduced by EVD at this step.

The above steps are similar to those of Algorithm~1 in \cite{re:lathauwer-blind-2013}.  
Next, Algorithm~1 in \cite{re:lathauwer-blind-2013} exploits the Vandermonde structure of $\mathbf{A}$ to obtain the corresponding generators and then estimates three factor matrices.  
However, in our system, these subsequent steps limit the achievable AoA estimation accuracy because the estimation of generators only relies on the rotational invariance of $\mathbf{A}$.  
Therefore, in our design, we propose to employ SVD and vector-reconstruction operations based on \eqref{eq:3-37} and \eqref{eq:3-38} to obtain the estimates of three factor matrices.

Specifically, in \eqref{eq:3-37}, after obtaining $\hat{\boldsymbol{\Psi}}$, we estimate $\{\mathbf{a}_{q}^{J_1},\mathbf{x}_q\}_{q\in \mathbb{Q}}$ through truncated SVD, where $\mathbf{a}_{q}^{J_1}=\mathbf{A}^{(J_1)}(:,q)$ and $\mathbf{x}_{q}=\mathbf{X}(:,q)$.
Here, we also temporarily neglect the effects of permutation and scaling ambiguities introduced by truncated SVD.
In \eqref{eq:3-37}, by defining $\mathbf{b}_{1,q}=\mathbf{U}\hat{\boldsymbol{\Psi}}(:,q) \in \mathbb{C}^{J_1K\times 1}$ and $\mathbf{B}_{1,q}=\textrm{vec}^{-1}(\mathbf{b}_{1,q}) \in \mathbb{C}^{K\times J_1}$, we have 
\begin{align}
	 \mathbf{x}_{q}
	 \left( \mathbf{a}_{q}^{J_1}\right)^{\mathrm{T}}=\mathbf{B}_{1,q}.
	\label{eq:3-44}
\end{align}
Based on \eqref{eq:3-44}, we compute the truncated SVD of $\mathbf{B}_{1,q}$, and get $\{\lambda_{1,q},\mathbf{e}_{1,q},\mathbf{f}_{1,q}\}$, where $\lambda_{1,q}$, $\mathbf{e}_{1,q}$, and $\mathbf{f}_{1,q}$ are the maximum singular value, the corresponding left singular vector, and the corresponding right singular vector, respectively.
The estimate $\hat{\mathbf{x}}_q$ of $\mathbf{x}_q $ and the estimate $\hat{\mathbf{a}}_{q}^{J_1} $ of $\mathbf{a}_{q}^{J_1} $ can be expressed as $\lambda_{1,q}\mathbf{e}_{1,q}$ and $(\mathbf{f}_{1,q})^*$, respectively.
Similarly, in \eqref{eq:3-38}, after acquiring $\hat{\boldsymbol{\Phi}}$, we estimate $\{\mathbf{a}_{q}^{J_2},\mathbf{c}_q\}_{q\in \mathbb{Q}}$ through truncated SVD, where $\mathbf{a}_{q}^{J_2}=\mathbf{A}^{(J_2)}(:,q)$ and $\mathbf{c}_{q}=\mathbf{C}(:,q)$.
In \eqref{eq:3-38}, by defining $\mathbf{b}_{2,q}=\mathbf{V}^*\boldsymbol{\Sigma} \hat{\boldsymbol{\Phi}}(:,q) \in \mathbb{C}^{J_2N_i\times 1}$ and $\mathbf{B}_{2,q}=\textrm{vec}^{-1}(\mathbf{b}_{2,q}) \in \mathbb{C}^{N_i\times J_2}$, we have 
\begin{align}
	\mathbf{c}_{q}
	\left( \mathbf{a}_{q}^{J_2}\right)^{\mathrm{T}}=\mathbf{B}_{2,q}.
	\label{eq:3-45}
\end{align}
Based on \eqref{eq:3-45}, we compute the truncated SVD of $\mathbf{B}_{2,q}$, and get $\{\lambda_{2,q},\mathbf{e}_{2,q},\mathbf{f}_{2,q}\}$, where $\lambda_{2,q}$, $\mathbf{e}_{2,q}$, and $\mathbf{f}_{2,q}$ are the maximum singular value, the corresponding left singular vector, and the corresponding right singular vector, respectively.
The estimate $\hat{\mathbf{c}}_q $ of $\mathbf{c}_q $ and the estimate $\hat{\mathbf{a}_{q}}^{J_2} $ of $\mathbf{a}_{q}^{J_2} $ can be expressed as $\lambda_{2,q}\mathbf{e}_{2,q}$ and $(\mathbf{f}_{2,q})^*$, respectively.
Then, we perform the vector-reconstruction operation.
Specifically, we derive the estimate $\hat{\mathbf{a}}_{q}$ of $\mathbf{a}_{q}$ by the estimates $\{\hat{\mathbf{a}}_{q}^{J_1},\hat{\mathbf{a}}_{q}^{J_2}\}$, where $\mathbf{a}_{q}=\mathbf{A}(:,q)  \in \mathbb{C}^{M_i\times 1}$.
To be specific, $\hat{\mathbf{a}}_{q}$ is formulated as
\begin{align}
	\hat{\mathbf{a}}_{q}(m)=\sum_{m_1+m_2=m+1}
	\frac{\hat{\mathbf{a}}_{q}^{J_1}(m_1)\times\hat{\mathbf{a}}_{q}^{J_2}(m_2)}{I_1}.
	\label{eq:3-49}
\end{align}
In \eqref{eq:3-49}, $m=1,\dots,M_i$, and $I_1$ denotes the number of the parameter pairs $\{m_1,m_2\}$ satisfying $m_1+m_2=m+1$, where $m_1 \in \{1,\dots,J_1\}$ and $m_2 \in \{1,\dots,J_2\}$.

Restoring the superscript $i$ and subscript $l$, we can directly obtain the estimate $\hat{\mathbf{A}}^{i}_{l}$ of $\mathbf{A}^{i}$, the estimate $\hat{\mathbf{X}}^{i}_{l}$ of $\mathbf{X}^{i}_{l}$, and the estimate $\hat{\mathbf{C}}^{i}_{l}$ of $\mathbf{C}^{i}_{l}$.
Owing to inherent permutation and scaling ambiguities, the estimated factor matrices $\{\hat{\mathbf{A}}^i_l,\hat{\mathbf{X}}^{i}_{l},\hat{\mathbf{C}}^{i}_{l}\}$ and the true factor matrices $\{\mathbf{A}^i,\mathbf{X}^{i}_{l},\mathbf{C}^{i}_{l}\}$ are related as 
\begin{align}
	&\hat{\mathbf{A}}^i_l=\mathbf{A}^i\boldsymbol{\Pi}_{l}^i\boldsymbol{\Delta}_{1,l}^i+\mathbf{W}_{1,l}^i, \label{eq:FM-RELATION-A}
	\\
	&\hat{{\mathbf{X}}}^{i}_{l}=\mathbf{X}^{i}_{l}\boldsymbol{\Pi}_{l}^i\boldsymbol{\Delta}_{2,l}^i+\mathbf{W}_{2,l}^i, \label{eq:FM-RELATION-B}\\
	&\hat{{\mathbf{C}}}^{i}_{l}=\mathbf{C}^{i}_{l}\boldsymbol{\Pi}_{l}^i\boldsymbol{\Delta}_{3,l}^i+\mathbf{W}_{3,l}^i, \label{eq:FM-RELATION-C}
\end{align}
where $\boldsymbol{\Pi}_{l}^i$ denotes a permutation matrix, and  $\{\boldsymbol{\Delta}_{1,l}^i,\boldsymbol{\Delta}_{2,l}^i,\boldsymbol{\Delta}_{3,l}^i\}$ are the unknown diagonal matrices satisfying $\boldsymbol{\Delta}_{1,l}^i\boldsymbol{\Delta}_{2,l}^i\boldsymbol{\Delta}_{3,l}^i=\mathbf{I}_Q$, and $\{\mathbf{W}_{1,l}^i,\mathbf{W}_{2,l}^i,\mathbf{W}_{3,l}^i\}$ represent equivalent noise items in the obtained factor matrices.

\begin{remark}
	When performing the CPD of $\boldsymbol{\mathcal{Y}}^{i}_{l}$, it is essential to examine the uniqueness condition, which guarantees that the CPD of $\boldsymbol{\mathcal{Y}}^{i}_{l}$ is unique, albeit up to permutation and scaling ambiguities.
	Then, the uniqueness condition is stated as follows \cite{re:lathauwer-blind-2013}.
	If 
	\begin{equation}
		\min((J_1-1)K,J_2N_i)\geq Q,
		\label{eq:cpd-uniqu-con-van}
	\end{equation}
	the CPD of $\boldsymbol{\mathcal{Y}}^{i}_{l}$ is unique, where $\{J_1, J_2\}$ are selected spatial smoothing parameters satisfying $J_1 + J_2 = M_i+1$.
	For a detailed proof, please refer to \cite{re:lathauwer-blind-2013}.
	Notice that in the subsequent simulations, it is sufficient to select any pair $\{J_1, J_2\}$ that satisfies $J_1 + J_2 = M_i + 1$ and the uniqueness condition.
	Considering that the number $Q$ of targets is typically smaller than these parameters $\{J_1,J_2,K,N_i\}$, the condition \eqref{eq:cpd-uniqu-con-van} is generally easy to satisfy. 
	Moreover, when $Q$ becomes relatively large, the condition \eqref{eq:cpd-uniqu-con-van} can still be met by increasing the antenna number $M_i$ of the RX $i$ or the number $N_i$ of samples.
\end{remark}

\begin{remark}
	We define the set $\mathbb{L}=\{0,1,\dots,L-1\}$.
	Although a total of $2L$ tensors $\{\boldsymbol{\mathcal{Y}}^{i}_{l}\}_{l\in \mathbb{L}}^{i\in \mathbb{I}}$ need to be performed CPD, the computational complexity of each decomposition is significantly reduced due to the exploitation of the Vandermonde structure of the factor matrix $\{\mathbf{A}^i\}_i\in \mathbb{I}$.
	Obviously, the computational complexity of the SVD- and EVD-based CPD scheme predominantly arises from two operations.
	One is the truncated SVD of $\mathbf{Y}_s$, which incurs a complexity of $\mathcal{O}(J_1J_2KN_iQ)$, and the other is the EVD of $\mathbf{U}_1^{\dagger}\mathbf{U}_2$, whose complexity is $\mathcal{O}((J_1-1)KQ^2+Q^3)$. 
	Therefore, the total computational complexity of the CPD part is $\mathcal{O}(LJ_1J_2KN_iQ+L(J_1-1)N_iQ^2+LQ^3)$, which means that the CPD part enjoys relatively low computational complexity.
\end{remark}

\subsection{Parameter Estimation from Factor Matrices}
\label{sec:dop}
In this subsection, we concentrate on the estimation of the AoAs and Doppler frequencies based on estimated factor matrices $\{\hat{\mathbf{A}}_{l}^i,\hat{{\mathbf{X}}}^{i}_{l}\}_{l\in\mathbb{L}}^{i\in \mathbb{I}}$ in \eqref{eq:FM-RELATION-A} and \eqref{eq:FM-RELATION-B}.

To facilitate the derivation, we first define a parameterized vector $\mathbf{g}(\rho,N_{\rho}) \in \mathbb{C}^{N_{\rho} \times 1}$ with the parameter $N_{\rho}$ denoting the vector length, the $n_{\rho}$-th element of which is expressed as $e^{j2\pi \rho n_{\rho} }$ with $n_{\rho}=0,1,\dots,N_{\rho}-1$.
Here, $\rho$ represents an arbitrarily given parameter.
In \eqref{eq:FM-RELATION-A}, we provisionally ignore the effect of the permutation matrix $\boldsymbol{\Pi}_l^i$.
Then, by defining $\hat{\mathbf{a}}^i_{q,l}=\hat{\mathbf{A}}^i_l(:,q)\in \mathbb{C}^{M_i\times 1}$ and $\mathbf{w}^i_{1,q,l}=\mathbf{W}^i_{1,l}(:,q)\in \mathbb{C}^{M_i\times 1}$, we have
\begin{align}
	\hat{\mathbf{a}}^i_{q,l}=\delta^i_{1,q,l}\mathbf{g}\left( \frac{\sin{\theta_q^i}}{2},M_i\right) +\mathbf{w}^i_{1,q,l},
	\label{eq:4-25}
\end{align}
where $\delta^i_{1,q,l}$ denotes the $q$-th diagonal element of $\boldsymbol{\Delta}^i_{1,l}$.
Next, we design a two-stage low-complexity scheme to estimate $\theta_q^i$ from $\hat{\mathbf{a}}^i_{q,l}$.
Specifically, since ${\mathbf{A}}^i$ is a Vandermonde matrix, we first utilize its rotational invariance property to derive an estimate, which is expressed as
\begin{align}
	\hat{\theta}_{q,l}^{i,c}\hspace{-0.05cm}=\hspace{-0.05cm}\arcsin\left(\frac{1}{\pi }\times\angle \left(\left( \hat{\mathbf{a}}^i_{q,l}(1\hspace{-0.05cm}:\hspace{-0.05cm}M_i-1)\right) ^{\mathrm{H}}\hat{\mathbf{a}}^i_{q,l}(2\hspace{-0.05cm}:\hspace{-0.05cm}M_i)\right)\right).
	\label{33}
\end{align}
In \eqref{33}, $\angle$ denotes the phase angle extraction operator.
Then, we perform a one-dimensional (1D) search over a narrow interval around $\hat{\theta}_{q,l}^{i,c}$ to obtain a refined estimate, which is given by 
\begin{align}
	\hat{\theta}_{q,l}^i=\mathop{\arg\max}\limits_{\theta\in \left[\hat{\theta}_{q,l}^{i,c}-\frac{\Delta \theta}{2},\hat{\theta}_{q,l}^{i,c}+\frac{\Delta \theta}{2}\right] } \left|\left( \hat{\mathbf{a}}^i_{q,l}\right) ^{\mathrm{H}}\mathbf{g}\left( \frac{\sin{\theta}}{2},M_i\right)\right|.
	\label{32}
\end{align}
In \eqref{32}, $\Delta \theta$ denotes the length of the search interval.
Compared with a direct 1D search, the two-stage scheme can significantly reduce the computational complexity.  
Specifically, the search interval of the direct 1D search for $\theta$ is $[-\pi/2, \pi/2]$.  
In contrast, in the practical simulations of the two-stage scheme, the 1D search interval only needs to be set to $[-0.05, 0.05]$, and the simulation results show that the estimation error approaches the corresponding CRLB when the SNR exceeds $-10\,\text{dB}$. 
By comparison, it can be observed that, under the same search resolution, the computational complexity of the two-stage scheme is only $0.0318$ times that of the direct 1D search.

In \eqref{eq:FM-RELATION-A}, given that the CPDs of $L$ tensors $\{\boldsymbol{\mathcal{Y}}_{l}^{i}\}_{l\in\mathbb{L}}$ are mutually independent, there may exist two or more distinct permutation matrices in $\{\boldsymbol{\Pi}_l^i\}_{l\in\mathbb{L}}$. 
Consequently, obtained $L$ AoA estimates $\{\hat{\theta}_{q,l}^i\}_{l\in\mathbb{L}}$ may not correspond to the same target-BD.  
Therefore, it is necessary to first determine the permutation matrices $\{\boldsymbol{\Pi}_l^i\}_{l\in\mathbb{L}}$ to ensure the correct alignment of the estimated $L$ factor matrices along each dimension.
Fortunately, $L$ sets of AoA estimates $\{\hat{\theta}_{1,l}^i,\hat{\theta}_{2,l}^i,\dots,\hat{\theta}_{Q,l}^i\}_{l\in\mathbb{L}}$ are merely permuted versions of the true AoAs $\{\theta_{1}^i,\theta_{2}^i,\dots,\theta_{Q}^i\}$. 
Therefore, without loss of generality, we assume $\boldsymbol{\Pi}_{0}^i=\mathbf{I}_Q$, and use the set $\{\hat{\theta}_{1,0}^i,\hat{\theta}_{2,0}^i,\dots,\hat{\theta}_{Q,0}^i\}$ as the reference set to estimate the permutation matrices $\{\boldsymbol{\Pi}_{l}^i\}_{l=1}^{L-1}$.
Specifically, we use the $Q$ AoA estimates $\{\hat{\theta}_{q,0}^i\}_{q\in\mathbb{Q}}$ to construct the reference vector $\mathbf{e}_0$ expressed as $\mathbf{e}_0=[\hat{\theta}_{1,0}^i,\hat{\theta}_{2,0}^i,\dots,\hat{\theta}_{Q,0}^i]^{\mathrm{T}}\in\mathbb{R}^{Q\times 1}$. 
Similarly, for each $l\in\{1,2,\dots,L-1\}$, we construct the vector $\mathbf{e}_l\in\mathbb{R}^{Q\times 1}$ according to the $Q$ AoA estimates $\{\hat{\theta}_{q,l}^i\}_{q\in\mathbb{Q}}$. 
The vector $\mathbf{e}_l$ depends on the placement order of $\{\hat{\theta}_{q,l}^i\}_{q\in\mathbb{Q}}$, and it admits $Q\,!$ possible permutation versions.
For each permutation, we compute the Euclidean distance between $\mathbf{e}_l$ and $\mathbf{e}_0$, and select the permutation yielding the minimum Euclidean distance. 
Based on the selected permutation order, the estimate $\hat{\boldsymbol{\Pi}}_l^i$ of the permutation matrix $\boldsymbol{\Pi}_l^i$ can be directly acquired.
In addition, we assume that $\mathbf{e}^{\min}_l$ denotes the vector corresponding to the selected permutation order.
Let $\hat{\theta}_{q,l}^{i,r}$ denote the $q$-th element of $\mathbf{e}^{\min}_l$ and let $\hat{\theta}_{q,0}^{i,r}=\hat{\theta}_{q,0}^{i}$.
Thus, the estimate $\hat{\theta}_{q}^i$ of the AoA ${\theta}_{q}^i$ can be expressed as
\begin{align}
	\hat{\theta}_{q}^i=\sum_{l=0}^{L-1}\hat{\theta}_{q,l}^{i,r}/L.
	\label{eq:theta_final}
\end{align}

Next, we estimate the Doppler frequencies from estimated factor matrices $\{\hat{{\mathbf{X}}}^{i}_{l}\}_{l\in\mathbb{L}}^{i\in \mathbb{I}}$ in \eqref{eq:FM-RELATION-B}.
According to \eqref{eq:FM-RELATION-B}, we first utilize the estimated $\hat{\boldsymbol{\Pi}}_l^i$ to mitigate the effect of the permutation matrix $\boldsymbol{\Pi}_l^i$.
We define two matrices $\tilde{{\mathbf{X}}}^{i}_{l}$ and $\tilde{{\mathbf{W}}}^{i}_{2,l}$, which are given by
\begin{align}
	\tilde{{\mathbf{X}}}^{i}_{l}=\hat{{\mathbf{X}}}^{i}_{l} \left( \hat{\boldsymbol{\Pi}}_l^i\right)^{-1},\tilde{{\mathbf{W}}}^{i}_{2,l}={{\mathbf{W}}}^{i}_{2,l}\left( \hat{\boldsymbol{\Pi}}_l^i\right)^{-1}.
\end{align}
Then, we define the equivalent BD symbol vector $\tilde{\boldsymbol{\alpha}}_{q,l} \in \mathbb{C}^{K\times 1}$, the $k$-th element of which is given by $\alpha_{q,k,l}+\beta_q^r$.
By defining $\tilde{\mathbf{x}}^i_{q,l}=\tilde{\mathbf{X}}^i_l(:,q)\in \mathbb{C}^{K\times 1}$ and $\tilde{\mathbf{w}}^i_{2,q,l}=\tilde{\mathbf{W}}^i_{2,l}(:,q)\in \mathbb{C}^{K\times 1}$, we have
\begin{align}
	\tilde{\mathbf{x}}^i_{q,l}=\delta^i_{2,q,l} e^{j2\pi f_q^ilT_b} \left( \tilde{\boldsymbol{\alpha}}_{q,l} \circledcirc\mathbf{g}\left( f_q^iT_r,K\right)\right)  +\tilde{\mathbf{w}}^i_{2,q,l},
	\label{eq:29}
\end{align}
where $\delta^i_{2,q,l}$ denotes the $q$-th diagonal element of $\boldsymbol{\Delta}^i_{2,l}$.
As observed from \eqref{eq:29}, the coupling between the equivalent BD symbol vector $\tilde{\boldsymbol{\alpha}}_{q,l}$ and the inter-symbol Doppler shift item $\mathbf{g}\left( f_q^iT_r,K\right)$ introduces a significant challenge in estimating the Doppler frequency $f_q^i$ from $\tilde{\mathbf{x}}^i_{q,l}$.
To overcome this challenge, the partial pilots $\{\alpha_{q,k,0}\}^{K-1}_{k=0}$ in Fig. \ref{fig:data} are designed to perform the coarse estimation for $f_q^i$.
Subsequently, we use the coarse estimate to eliminate the effect of the terms $\{e^{j2\pi f_q^ilT_b},\mathbf{g}\left( f_q^iT_r,K\right)\}$ in $\tilde{\mathbf{x}}^i_{q,l}$, and then perform the BD symbol detection task.
Then, all the detected BD symbols are utilized for the refined estimation for $f_q^i$.

To be specific, when $l=0$, for each $k\in \{0,1,\dots,K-1\}$, we have $\alpha_{q,k,0}=1$, and then we can get
\begin{align}
	\tilde{\mathbf{x}}^i_{q,0}=\delta^i_{2,q,0}\left( 1+\beta_q^r\right)  \mathbf{g}\left( f_q^iT_r,K\right)  +\tilde{\mathbf{w}}^i_{2,q,0}.
	\label{eq:30}
\end{align}
Notice that, the structure of $\tilde{\mathbf{x}}^i_{q,0}$ in \eqref{eq:30} is similar to that of $\hat{\mathbf{a}}^i_{q,l}$ in \eqref{eq:4-25}.
Then, the two-stage low-complexity scheme can also be utilized to obtain a coarse estimate $\hat{f}_{q,0}^i$ from $\tilde{\mathbf{x}}^i_{q,0}$.
After detecting the BD symbols and obtaining the estimate $\hat{\beta}_q^r$ of $\beta_q^r$, we can obtain the estimate $\hat{\tilde{\boldsymbol{\alpha}}}_{q,l}$ of ${\tilde{\boldsymbol{\alpha}}}_{q,l}$.
Moreover, the refined estimation for $f_q^i$ is carried out using all the transmitted BD symbols.
In particular, for $l=1,2,\dots,L-1$, we have
\begin{align}
	\hat{f}_{q,l}^i=\mathop{\arg\max}\limits_{f\in [\hat{f}_{q,0}^i-\frac{\Delta f}{2},\hat{f}_{q,0}^i+\frac{\Delta f}{2}]} \left|\left( \tilde{\mathbf{x}}^i_{q,l}\oslash\hat{\tilde{\boldsymbol{\alpha}}}_{q,l}\right) ^{\mathrm{H}}\mathbf{g}\left( fT_r,K\right)\right|,
	\label{eq:jpesd-pe-fd}
\end{align}
where $\Delta f$ represents the length of the narrow search interval.
Then, the refined estimate $\hat{f}_{q}^i$ of $f^i_q$ can be expressed as
\begin{align}
	\hat{f}_{q}^i=\sum_{l=0}^{L-1}\hat{f}_{q,l}^i/L.
	\label{eq:jpesd-pe-fd-final}
\end{align}

\subsection{BD Symbol Detection from Factor Matrices}
In this subsection, based on the estimated factor matrices $\{\tilde{{\mathbf{X}}}^{i}_{l}\}_{l\in\mathbb{L}}^{i\in \mathbb{I}}$ and the estimated Doppler frequencies $\{\hat{f}_{q,0}^i\}_{i\in \mathbb{I}}$, we perform the BD symbol detection.

According to \eqref{eq:29}, we first utilize the coarse estimate $\hat{f}_{q,0}^i$ to eliminate the effect of two terms $\{e^{j2\pi f_q^ilT_b},\mathbf{g}\left( f_q^iT_r,K\right)\}$ in $\tilde{\mathbf{x}}^i_{q,l}$, which is expressed as
\begin{align}
	\mathbf{d}^i_{q,l}
	&=\tilde{\mathbf{x}}^i_{q,l}\oslash\mathbf{g}\left( \hat{f}_{q,0}^i T_r,K\right)/e^{j2\pi \hat{f}_{q,0}^ilT_b}
	\notag \\&
	=\delta^i_{2,q,l}  \tilde{\boldsymbol{\alpha}}_{q,l} +\boldsymbol{\omega}^i_{q,l}.
	\label{eq:37}
\end{align}
In \eqref{eq:37}, $\boldsymbol{\omega}^i_{q,l}=\tilde{\mathbf{w}}^i_{2,q,l}\oslash\mathbf{g}\left( \hat{f}_{q,0}^i T_r,K\right)/e^{j2\pi \hat{f}_{q,0}^ilT_b}$, which can be modeled as a CSCG noise \cite{re:low-rank-zhouzhou-2017}.
Thus, we have $\boldsymbol{\omega}^i_{q,l} \sim \mathcal{CN}(\mathbf{0}_{K},\sigma^2_{i,q,l}\mathbf{I}_{K})$, where the noise power $\sigma^2_{i,q,l}$ is unknown.
Next, we define $d_{q,k,l}^i$ as the $k$-th element of $\mathbf{d}^i_{q,l}$ with $k=0,1,\dots,K-1$.
Since the BPSK modulation scheme is adopted for each BD, detecting $\alpha_{q,k,l}$ from $d_{q,k,l}^i$ becomes a binary hypothesis testing problem.
The corresponding maximum likelihood (ML) detection rule is given by \eqref{eq:binary-test-ml-panjue}.
\begin{figure*}[htb]
\begin{equation}
	\hat{\alpha}_{q,k,l}=
	\left\{
	\begin{aligned}
		&1,\,\,\textrm{if} \left|d_{q,k,l}^i-\delta^i_{2,q,l}\left(-1+\beta_q^r\right)\right|^2>
		\left|d_{q,k,l}^i-\delta^i_{2,q,l}\left( 1+\beta_q^r\right)\right|^2,\\
		&-1,\,\,\textrm{if}  \left|d_{q,k,l}^i-\delta^i_{2,q,l}\left(-1+\beta_q^r\right)\right|^2<
		\left|d_{q,k,l}^i-\delta^i_{2,q,l}\left( 1+\beta_q^r\right)\right|^2.
	\end{aligned}
	\right.
	\label{eq:binary-test-ml-panjue}
\end{equation}
\end{figure*}
For each $l\in \{1,2,\dots,L-1\}$, the pilots $\{\alpha_{q,k,l}\}_{k=0,1}$ shown in Fig. \ref{fig:data} are employed to estimate $\{\delta^i_{2,q,l},\beta_q^r\}$.
Specifically, the estimate $\hat{\delta}^i_{2,q,l}$ of $\delta^i_{2,q,l}$ is given by 
\begin{align}
	\hat{\delta}^i_{2,q,l}=\frac{\left( d_{q,0,l}^i-d_{q,1,l}^i\right)}{2},
	\label{eq:jpesd-dd-ce-c}
\end{align}
and the estimate $\hat{\beta}_q^r$ of $\beta_q^r$ is expressed as
\begin{align}
	\hat{\beta}_q^r=\frac{\left( d_{q,0,l}^i+d_{q,1,l}^i\right)}{2\hat{\delta}^i_{2,q,l}}.
	\label{eq:jpesd-dd-ce-beta}
\end{align}

\subsection{Parameter Association and Link Combination}
\subsubsection{Parameter association}
The lack of parameter association refers to the fact that the parameters estimated from different RXs can not be naturally paired. 
This issue is inherent to multistatic radar sensing.
Specifically, from \eqref{eq:theta_final} and \eqref{eq:jpesd-pe-fd-final}, only two sets of parameters of $Q$ target-BDs, $\{\hat{\theta}^1_q,\hat{f}^1_q\}_{q\in\mathbb{Q}}$ from the RX 1 and $\{\hat{\theta}^2_{q^{\prime}},\hat{f}^2_{q^{\prime}}\}_{q^{\prime}\in\mathbb{Q}}$ from the RX 2, are acquired. 
No direct correspondence exists between these two sets of parameters, making it unclear which two pairs of parameters are associated with the same target-BD.
This ambiguity prevents the localization of targets and estimation of their velocities.
Fortunately, in the R-ISABC system, the detected BD symbols can be utilized to associate the target's parameter pairs.
On the one hand, the identity information of the target can be extracted from the detected BD symbols, thereby allowing us to associate the two parameter pairs corresponding to the same target-BD. 
On the other hand, the detected BD symbols can be directly employed in the association process, as elaborated below.
If the RX~1 and RX~2 detect the BD symbols transmitted by the same target-BD, the corresponding detected symbol vectors exhibit the minimum Euclidean distance in the vector space.
We denote the detected BD symbols from the RX 1 and the RX 2 as $\{\hat{\alpha}_{q,k,l}^1\}_{q\in\mathbb{Q}}$ and $\{\hat{\alpha}_{q^{'},k,l}^2\}_{q^{'}\in\mathbb{Q}}$, respectively.
For each $q\in \mathbb{Q}$ and $q^{'}\in \mathbb{Q}$, we define the vectors $\hat{\boldsymbol{\alpha}}^1_q=[\hat{\alpha}_{q,0,0}^1,\hat{\alpha}_{q,0,1}^1,\dots,\hat{\alpha}_{q,K-1,L-1}^1]^{\mathrm{T}} \in \mathbb{R}^{KL\times 1}$ and $\hat{\boldsymbol{\alpha}}^2_{q^{'}}=[\hat{\alpha}_{{q^{'}},0,0}^2,\hat{\alpha}_{{q^{'}},0,1}^2,\dots,\hat{\alpha}_{{q^{'}},K-1,L-1}^2]^{\mathrm{T}}\in \mathbb{R}^{KL\times 1}$.
For each $q\in\mathbb{Q}$, we compute the Euclidean distances between $\hat{\boldsymbol{\alpha}}^{1}_{q}$ and the $Q$ vectors $\{\hat{\boldsymbol{\alpha}}^{2}_{q'}\}_{q'\in\mathbb{Q}}$, and identify the index that yields the minimum distance. 
Without loss of generality, we denote this index by $q$.
Consequently, the $q$-th parameter pair $\{\hat{\theta}^{1}_{q},\hat{f}^{1}_{q}\}$ and the $q$-th parameter pair $\{\hat{\theta}^{2}_{q},\hat{f}^{2}_{q}\}$ correspond to the same target-BD.

\subsubsection{Link combination}
After parameter association, there are two signal samples, i.e., $d^1_{q,k,l}$ and $d^2_{q,k,l}$, which are utilized for the detection of the BD symbol $\alpha_{q,k,l}$.
The performance of BD symbol detection can be further enhanced by combining $d^1_{q,k,l}$ and $d^2_{q,k,l}$.
Similar to \eqref{eq:binary-test-ml-panjue}, the new detection rule can be expressed as \eqref{eq:jpesd-linkc-panjue}.
\begin{figure*}[htb]
\begin{equation}
	\hat{\alpha}_{q,k,l}=
	\left\{
	\begin{aligned}
		&1,\,\,\textrm{if} \sum_{i=1}^{2}\frac{\left|d^i_{q,k,l}-\delta^i_{2,q,l}\left(-1+\beta_q^r\right)\right|^2}{\sigma^2_{i,q,l}}>	\sum_{i=1}^{2}\frac{\left|d^i_{q,k,l}-\delta^i_{2,q,l}\left( 1+\beta_q^r\right)\right|^2}{\sigma^2_{i,q,l}},\\
		&-1,\,\,\textrm{if}  \sum_{i=1}^{2}\frac{\left|d^i_{q,k,l}-\delta^i_{2,q,l}\left(-1+\beta_q^r\right) \right|^2}{\sigma^2_{i,q,l}}<	\sum_{i=1}^{2}\frac{\left|d^i_{q,k,l}-\delta^i_{2,q,l}\left( 1+\beta_q^r\right)\right|^2}{\sigma^2_{i,q,l}}.
	\end{aligned}
	\right.
	\label{eq:jpesd-linkc-panjue}
\end{equation}
	{\noindent} \rule[0pt]{18cm}{0.05em}
\end{figure*}
In \eqref{eq:jpesd-linkc-panjue}, the estimation expressions of $\{{\delta}^i_{2,q,l},\beta_q^r\}_{i\in \mathbb{I}}$ are given by \eqref{eq:jpesd-dd-ce-c} and \eqref{eq:jpesd-dd-ce-beta}.
For the estimation of $\{\sigma^2_{i,q,l}\}_{i\in \mathbb{I}}$, we first utilize the detected BD symbols $\{\hat{\alpha}_{q,k,l}\}_{k=0}^{K-1}$ and estimated parameters $\{\hat{\delta}^i_{2,q,l},\hat{\beta}_q^r\}$ to obtain the estimate $\hat{\mathbf{d}}^{i}_{q,l}$ of the vector $\mathbf{d}^{i}_{q,l}$.
The $k$-th element of $\hat{\mathbf{d}}^{i}_{q,l}$ is $\hat{\delta}^i_{2,q,l}(\hat{\alpha}_{q,k,l}+\hat{\beta}_q^r)$.
Then, the estimate $\hat{\sigma}^2_{i,q,l}$ of $\sigma^2_{i,q,l}$ can be expressed as
\begin{align}
	\hat{\sigma}^2_{i,q,l}=	\left\|\mathbf{d}^{i}_{q,l}-\hat{\mathbf{d}}^{i}_{q,l}\right\|_2^2/K.
\end{align}

\subsection{Estimation Expressions for Positions and Velocities of Targets}
The equation of the line on which the $q$-th target-BD and the RX 1 lie is expressed as
\begin{align}
	\tan{\hat{\theta}_q^1}x+y=y_{r,1}-\tan{\hat{\theta}_q^1}x_{r,1}. 
	\label{lineq1}
\end{align}
Similarly, the equation of the line on which the $q$-th target-BD and the RX 2 lie is given by
\begin{align}
	\tan{\hat{\theta}_q^2}x+y=y_{r,2}-\tan{\hat{\theta}_q^2}x_{r,2}.
	\label{lineq2}
\end{align}
By combining \eqref{lineq1} and \eqref{lineq2}, we can get the estimate $(\hat{x}_q,\hat{y}_q)$ of the position $(x_q,y_q)$ of the $q$-th target-BD, which is given by
\begin{equation}
	\left\{
	\begin{aligned}
		&\hat{x}_q=\frac{y_{r,2}-y_{r,1}-\tan{\hat{\theta}_q^2}x_{r,2}+\tan{\hat{\theta}_q^1}x_{r,1}}{\tan{\hat{\theta}_q^2}-\tan{\hat{\theta}_q^1}},  \\
		&\hat{y}_q=\frac{\tan{\hat{\theta}_q^1}\tan{\hat{\theta}_q^2}(x_{r,2}-x_{r,1})+\tan{\hat{\theta}_q^2}y_{r,1}-\tan{\hat{\theta}_q^1}y_{r,2}}{\tan{\hat{\theta}_q^2}-\tan{\hat{\theta}_q^1}} .
	\end{aligned}
	\label{eq:xqyq}
	\right.
\end{equation}

Next, we define the unit direction vectors $\{\mathbf{p}_{q}^t,\mathbf{p}_{q}^{r,1},\mathbf{p}_{q}^{r,2}\}$, which are expressed as
\begin{align}
	&\mathbf{p}_{q}^t=\frac{1}{\sqrt{(x_{q}-x_t)^2+(y_{q}-y_{t})^2}}[x_{q}-x_t,y_{q}-y_{t}]^{\mathrm{T}}, \label{eq:49}\\
	&\mathbf{p}_{q}^{r,1}\hspace{-0.05cm}=\hspace{-0.05cm}\frac{1}{\sqrt{(x_{r,1}\hspace{-0.05cm}-\hspace{-0.05cm}x_q)^2\hspace{-0.05cm}+\hspace{-0.05cm}(y_{r,1}\hspace{-0.05cm}-\hspace{-0.05cm}y_{q})^2}}[x_{r,1}-x_q,y_{r,1}\hspace{-0.05cm}-\hspace{-0.05cm}y_{q}]^{\mathrm{T}}, \label{eq:50}\\
	&\mathbf{p}_{q}^{r,2}\hspace{-0.05cm}=\hspace{-0.05cm}\frac{1}{\sqrt{(x_{r,2}\hspace{-0.05cm}-\hspace{-0.05cm}x_q)^2\hspace{-0.05cm}+\hspace{-0.05cm}(y_{r,2}\hspace{-0.05cm}-\hspace{-0.05cm}y_{q})^2}}[x_{r,2}-x_q,y_{r,2}\hspace{-0.05cm}-\hspace{-0.05cm}y_{q}]^{\mathrm{T}}. \label{eq:51}
\end{align}
Then, according to \eqref{eq:velocity} and \eqref{eq:total-velocity}, we have
\begin{align}
	&(\mathbf{p}_{q}^t+\mathbf{p}_{q}^{r,1})^{\mathrm{T}}\mathbf{v}_q=\frac{c}{f_c}\hat{f}_q^1,
	\label{lineq3}
	\\
	&(\mathbf{p}_{q}^t+\mathbf{p}_{q}^{r,2})^{\mathrm{T}}\mathbf{v}_q=\frac{c}{f_c}\hat{f}_q^2.
	\label{lineq4}
\end{align}
Define the coefficient matrix $\mathbf{H}_v$ and the vector $\hat{\mathbf{f}}_q$, which are expressed as $\mathbf{H}_v=[\mathbf{p}_{q}^t+\mathbf{p}_{q}^{r,1},\mathbf{p}_{q}^t+\mathbf{p}_{q}^{r,2}]^{\mathrm{T}}$ and $\hat{\mathbf{f}}_q=[\hat{f}_q^1,\hat{f}_q^2]^{\mathrm{T}}$, respectively. 
Then, the estimate $\hat{\mathbf{v}}_q$ of $\mathbf{v}_q$ is given by
\begin{align}
	\hat{\mathbf{v}}_q=\frac{c}{f_c}\mathbf{H}_v^{\dagger}\hat{\mathbf{f}}_q.
	\label{eq:vxqvyq}
\end{align}
In \eqref{eq:49}-\eqref{eq:51}, $(x_q,y_q)$ is substituted with $(\hat{x}_q,\hat{y}_q)$ in \eqref{eq:xqyq}.

\begin{remark}
	In this CPD-assisted joint parameter estimation and BD symbol detection framework, we do not consider real-world hardware impairments, such as the phase noise of the Phase-Locked Loop (PLL). 
	Although these hardware impairments can affect the system performance,	the core contribution of this work lies in introducing a BC system to address the target identification problem, and developing the R-ISABC system.
	In this work, we mainly establish the fundamental signal models and design the corresponding sensing and BD symbol detection framework to accomplish the basic sensing and BC functionalities, with our emphasis placed on theoretical derivations and analytical evaluations rather than hardware implementation. 
	Consequently, hardware impairments, with the phase noise of the PLL as a representative example, are not considered in this work and will be investigated in our future hardware-validation work.
\end{remark}

\section{Cramér-Rao Lower Bound Analysis}
\label{sec:crb}
In this section, we derive the FIM and obtain the CRLB to assess the parameter estimation performance.

Combining \eqref{eq:2-12}, \eqref{eq:13}, and \eqref{eq:14}, we first define the obtained vector $\mathbf{r}_{k,l,n}^i \in \mathbb{C}^{M_i \times 1}$ after performing the truncation operation given by
\begin{align}
	\mathbf{r}_{k,l,n}^i=&\sum_{q=1}^{Q}h_q^i
	\left( \alpha_{q,k,l}+\beta_q^r\right) e^{j2\pi f_q^i(kT_{r}+lT_{b}+nT_{s})}
	\notag\\&
	\times e^{j2\pi f_q^iN^i_{q_2}T_{s}}s_{q,l,n}^i
	\mathbf{a}\left( \theta^i_q\right)+\mathbf{w}_{k,l,n}^i,
	\label{eq:crlb-1}
\end{align}
where $k=0,1,\dots,K-1$, $l=0,1,\dots,L-1$, and $n=0,1,\dots,N_i-1$.
In \eqref{eq:crlb-1}, $s_{q,l,n}^i=s_q(t-\tau_q^i)|_{t=kT_{r}+lT_{b}+(n+N^i_{q_2})T_{s}}$, and $\mathbf{w}_{k,l,n}^i \in \mathbb{C}^{M_i \times 1}$ represents the CSCG noise vector.
Subsequently, we define the vector $\mathbf{z}^i_q \in\mathbb{C}^{KLN_i \times 1}$, the $(kLN_i+lN_i+n)$-th element of which is expressed as $h_q^i
\left( \alpha_{q,k,l}+\beta_q^r\right) e^{j2\pi f_q^i(kT_{r}+lT_{b}+nT_{s})} e^{j2\pi f_q^iN^i_{q_2}T_{s}}s_{q,l,n}^i$.
We define the BD symbol vector $\boldsymbol{\alpha}_q\in\mathbb{C}^{KL \times 1}$, the $(kL+l)$-th element of which is given by $\alpha_{q,k,l}$, and define the vector $\mathbf{s}_q^i\in\mathbb{C}^{LN_i \times 1}$, the $(lN_i+n)$-th element of which is written as $e^{j2\pi f_q^iN^i_{q_2}T_{s}}s_{q,l,n}^i$.
Then, $\mathbf{z}^i_q $ can be rewritten as
\begin{align}
	\mathbf{z}^i_q=&h_q^i
		(\mathbf{1}_K \otimes \mathbf{s}_q^i)
			\circledcirc  ((\boldsymbol{\alpha}_q+\beta^r_q\mathbf{1}_{KL}) \otimes \mathbf{1}_{N_i})
	\notag \\&
	\circledcirc 
	\left( \mathbf{g}\left( f_q^iT_b,KL\right)  \otimes \mathbf{g}\left( f_q^iT_s,N_i\right) \right) .
\end{align}
Subsequently, we define the vector $\mathbf{r}^i \in\mathbb{C}^{M_iKLN_i \times 1}$ as
\begin{align*}
	\mathbf{r}^i=\left[\left( \mathbf{r}_{0,0,0}^i\right) ^{\mathrm{T}},\left( \mathbf{r}_{0,0,1}^i\right) ^{\mathrm{T}},\dots,\left( \mathbf{r}_{K-1,L-1,N_i-1}^i\right) ^{\mathrm{T}}\right]^{\mathrm{T}},
\end{align*} 
which can be expressed as
\begin{align}
	\mathbf{r}^i=\sum_{q=1}^{Q} \mathbf{z}^i_q \otimes  \mathbf{a}_q^i +\mathbf{W}^i.
	\label{eq:crlb}
\end{align}
In \eqref{eq:crlb}, $\mathbf{a}^i_q=\mathbf{a}\left( \theta^i_q\right)$, and $\mathbf{W}^i\in\mathbb{C}^{M_iKLN_i \times 1}$ denotes the CSCG noise matrix with $\sigma^2_i$ representing the power.

Next, we define the parameter vector $\boldsymbol{\eta}^i \in \mathbb{R}^{6Q\times 1}$ as
\begin{align*}
	\boldsymbol{\eta}^i = [&\theta^i_1,\dots,\theta^i_Q,f^i_1,\dots,f^i_Q,
	\notag \\&
	\mathcal{R}({h}^i_1),\dots,\mathcal{R}({h}^i_Q),\mathcal{I}({h}^i_1),\dots,\mathcal{I}({h}^i_Q),
	\notag \\&
	\mathcal{R}(\beta^r_1),\dots,\mathcal{R}(\beta^r_Q),	\mathcal{I}(\beta^r_1),\dots,\mathcal{I}(\beta^r_Q)]^{\mathrm{T}}.
\end{align*}
Then, according to the definition of the FIM \cite{re:sde-vincent-2013}, the $(\xi_1,\xi_2)$-th element of the FIM $\mathbf{J}_{\boldsymbol{\eta}^i} \in \mathbb{R}^{6Q\times 6Q}$ is expressed as
\begin{align}
	\mathbf{J}_{\boldsymbol{\eta}^i}({\xi_1},{\xi_2})=\frac{2}{\sigma_i^2}  \mathcal{R}\left\{ \left( \frac{\partial \mathbf{r}^i}{\partial \eta^i_{\xi_1}}\right) ^{\mathrm{H}}\frac{\partial \mathbf{r}^i}{\partial \eta^i_{\xi_2}}\right\}  ,
	\label{eq:crb-fim-kl}
\end{align}
where $\eta^i_{\xi_1}$ and $\eta^i_{\xi_2}$ are the ${\xi_1}$-th and the ${\xi_2}$-th elements of $\boldsymbol{\eta}^i$, respectively, and $\xi_1,\xi_2 \in \{1,\dots,6Q\}$.

In analogy to the definition of $\mathbf{g}(\rho,N_{\rho})$, we define a new parameterized vector $\mathbf{f}(\rho,N_{\rho}) \in \mathbb{C}^{N_{\rho} \times 1}$, whose $n_{\rho}$-th entry is given by $j2\pi\rho n_{\rho}$ with $n_{\rho}= 0, 1, \dots, N_{\rho}-1$.
Subsequently, we derive the first-order partial derivatives of $\mathbf{r}^i$, i.e., $	\left\{\frac{\partial \mathbf{r}^i}{\partial \theta^i_q},
\frac{\partial \mathbf{r}^i}{\partial f^i_q},\frac{\partial \mathbf{r}^i}{\partial \mathcal{R}({h}^i_q)},\frac{\partial \mathbf{r}^i}{\partial \mathcal{I}({h}^i_q)},\frac{\partial \mathbf{r}^i}{\partial \mathcal{R}(\beta^r_q)},\frac{\partial \mathbf{r}^i}{\partial \mathcal{I}(\beta^r_q)}\right\}_{q\in \mathbb{Q}}$, which are given by
\begin{align}
	&\frac{\partial \mathbf{r}^i}{\partial \theta^i_q}=\left( \mathbf{f}\left( \frac{\cos{\theta^i_q}}{2},M_i\right) \circledcirc\mathbf{a}^i_q\right) \otimes \mathbf{z}^i_q, \label{eq:4-derivative-1}
	\\ &
	\frac{\partial\mathbf{r}^i}{\partial f^i_q}
	\notag\\& =
	 \left( \mathbf{z}^i_q
	\circledcirc  
	\left( 
	 \mathbf{1}_{KL} \otimes
	\mathbf{f}\left(T_s,N_i\right) +\mathbf{f}\left(T_b,KL\right) \otimes \mathbf{1}_{N_i}
	\right)\right)\otimes \mathbf{a}^i_q, \label{eq:4-derivative-2}
	\\&
	\frac{\partial\mathbf{r}^i}{\partial \mathcal{R}({h}^i_q)}
	=\frac{\mathbf{z}^i_q}{h^i_q} \otimes \mathbf{a}^i_q, \label{eq:4-derivative-5}
	\\ &
	\frac{\partial\mathbf{r}^i}{\partial \mathcal{I}({h}^i_q)}
	=\frac{j\times\mathbf{z}^i_q}{h^i_q} \otimes \mathbf{a}^i_q, \label{eq:4-derivative-6}
	\\ &
	\frac{\partial\mathbf{r}^i}{\partial \mathcal{R}(\beta^r_q)}
	=\left( \mathbf{z}^i_q
	\oslash 
	\left( (\boldsymbol{\alpha}_q+\beta^r_q\mathbf{1}_{KL}) \otimes \mathbf{1}_{N_i} \right)\right) \otimes \mathbf{a}^i_q  , \label{eq:4-derivative-7}
	\\ &
	\frac{\partial\mathbf{r}^i}{\partial \mathcal{I}(\beta^r_q)}
	=\left( j\times\mathbf{z}^i_q
	\oslash 
	\left( (\boldsymbol{\alpha}_q+\beta^r_q\mathbf{1}_{KL}) \otimes \mathbf{1}_{N_i} \right)\right)\otimes \mathbf{a}^i_q  . \label{eq:4-derivative-8}
\end{align}
\begin{figure*}[htp]
	\begin{equation}
			\mathbf{J}_{\boldsymbol{\eta}^i}=
			\frac{2}{\sigma_i^2}\mathcal{R}
			\begin{bmatrix}
				\boldsymbol{\Upsilon}_{\theta}^{\mathrm{H}}\boldsymbol{\Upsilon}_{\theta}
				&					\boldsymbol{\Upsilon}_{\theta}^{\mathrm{H}}\boldsymbol{\Upsilon}_{f}
				&			\boldsymbol{\Upsilon}_{\theta}^{\mathrm{H}}\boldsymbol{\Upsilon}_{ \mathcal{R}({h})}
				&		\boldsymbol{\Upsilon}_{\theta}^{\mathrm{H}}\boldsymbol{\Upsilon}_{ \mathcal{I}({h})}
				&		\boldsymbol{\Upsilon}_{\theta}^{\mathrm{H}}\boldsymbol{\Upsilon}_{\mathcal{R}(\beta^r)}
				&		\boldsymbol{\Upsilon}_{\theta}^{\mathrm{H}}\boldsymbol{\Upsilon}_{\mathcal{I}(\beta^r)}
				\\
				\boldsymbol{\Upsilon}_{f}^{\mathrm{H}}\boldsymbol{\Upsilon}_{\theta}
				&					\boldsymbol{\Upsilon}_{f}^{\mathrm{H}}\boldsymbol{\Upsilon}_{f}
				&			\boldsymbol{\Upsilon}_{f}^{\mathrm{H}}\boldsymbol{\Upsilon}_{ \mathcal{R}({h})}
				&		\boldsymbol{\Upsilon}_{f}^{\mathrm{H}}\boldsymbol{\Upsilon}_{ \mathcal{I}({h})}
				&		\boldsymbol{\Upsilon}_{f}^{\mathrm{H}}\boldsymbol{\Upsilon}_{\mathcal{R}(\beta^r)}
				&		\boldsymbol{\Upsilon}_{f}^{\mathrm{H}}\boldsymbol{\Upsilon}_{\mathcal{I}(\beta^r)}
				\\
				\boldsymbol{\Upsilon}_{ \mathcal{R}({h})}^{\mathrm{H}}\boldsymbol{\Upsilon}_{\theta}
				&
				\boldsymbol{\Upsilon}_{ \mathcal{R}({h})}^{\mathrm{H}}\boldsymbol{\Upsilon}_{f}
				&			\boldsymbol{\Upsilon}_{ \mathcal{R}({h})}^{\mathrm{H}}\boldsymbol{\Upsilon}_{ \mathcal{R}({h})}
				&		\boldsymbol{\Upsilon}_{ \mathcal{R}({h})}^{\mathrm{H}}\boldsymbol{\Upsilon}_{ \mathcal{I}({h})}
				&		\boldsymbol{\Upsilon}_{ \mathcal{R}({h})}^{\mathrm{H}}\boldsymbol{\Upsilon}_{\mathcal{R}(\beta^r)}
				&		\boldsymbol{\Upsilon}_{ \mathcal{R}({h})}^{\mathrm{H}}\boldsymbol{\Upsilon}_{\mathcal{I}(\beta^r)}
				\\
				\boldsymbol{\Upsilon}_{ \mathcal{I}({h})}^{\mathrm{H}}\boldsymbol{\Upsilon}_{\theta}
				&	
				\boldsymbol{\Upsilon}_{ \mathcal{I}({h})}^{\mathrm{H}}\boldsymbol{\Upsilon}_{f}
				&			\boldsymbol{\Upsilon}_{ \mathcal{I}({h})}^{\mathrm{H}}\boldsymbol{\Upsilon}_{ \mathcal{R}({h})}
				&		\boldsymbol{\Upsilon}_{ \mathcal{I}({h})}^{\mathrm{H}}\boldsymbol{\Upsilon}_{ \mathcal{I}({h})}
				&		\boldsymbol{\Upsilon}_{ \mathcal{I}({h})}^{\mathrm{H}}\boldsymbol{\Upsilon}_{\mathcal{R}(\beta^r)}
				&		\boldsymbol{\Upsilon}_{ \mathcal{I}({h})}^{\mathrm{H}}\boldsymbol{\Upsilon}_{\mathcal{I}(\beta^r)}
				\\
				\boldsymbol{\Upsilon}_{\mathcal{R}(\beta^r)}^{\mathrm{H}}\boldsymbol{\Upsilon}_{\theta}
				&	
				\boldsymbol{\Upsilon}_{\mathcal{R}(\beta^r)}^{\mathrm{H}}\boldsymbol{\Upsilon}_{f}
				&			\boldsymbol{\Upsilon}_{\mathcal{R}(\beta^r)}^{\mathrm{H}}\boldsymbol{\Upsilon}_{ \mathcal{R}({h})}
				&		\boldsymbol{\Upsilon}_{\mathcal{R}(\beta^r)}^{\mathrm{H}}\boldsymbol{\Upsilon}_{ \mathcal{I}({h})}
				&		\boldsymbol{\Upsilon}_{\mathcal{R}(\beta^r)}^{\mathrm{H}}\boldsymbol{\Upsilon}_{\mathcal{R}(\beta^r)}
				&		\boldsymbol{\Upsilon}_{\mathcal{R}(\beta^r)}^{\mathrm{H}}\boldsymbol{\Upsilon}_{\mathcal{I}(\beta^r)}
				\\	
				\boldsymbol{\Upsilon}_{\mathcal{I}(\beta^r)}\boldsymbol{\Upsilon}_{\theta}
				&	
				\boldsymbol{\Upsilon}_{\mathcal{I}(\beta^r)}^{\mathrm{H}}\boldsymbol{\Upsilon}_{f}
				&			\boldsymbol{\Upsilon}_{\mathcal{I}(\beta^r)}^{\mathrm{H}}\boldsymbol{\Upsilon}_{ \mathcal{R}({h})}
				&		\boldsymbol{\Upsilon}_{\mathcal{I}(\beta^r)}^{\mathrm{H}}\boldsymbol{\Upsilon}_{ \mathcal{I}({h})}
				&		\boldsymbol{\Upsilon}_{\mathcal{I}(\beta^r)}^{\mathrm{H}}\boldsymbol{\Upsilon}_{\mathcal{R}(\beta^r)}
				&		\boldsymbol{\Upsilon}_{\mathcal{I}(\beta^r)}^{\mathrm{H}}\boldsymbol{\Upsilon}_{\mathcal{I}(\beta^r)}
			\end{bmatrix}.
			\normalsize
			\label{eq:4-FIM}
	\end{equation}
	{\noindent} \rule[0pt]{18cm}{0.05em}
\end{figure*}
Then, we define six matrices
\begin{align*}
	\{\boldsymbol{\Upsilon}_{\theta},\boldsymbol{\Upsilon}_{f},\boldsymbol{\Upsilon}_{ \mathcal{R}({h})},\boldsymbol{\Upsilon}_{ \mathcal{I}({h})},\boldsymbol{\Upsilon}_{ \mathcal{R}(\beta^r)},\boldsymbol{\Upsilon}_{ \mathcal{I}(\beta^r)}\},
\end{align*}
as $\boldsymbol{\Upsilon}_{\theta}=[\frac{\partial \mathbf{r}^i}{\partial \theta^i_1},\dots, \frac{\partial \mathbf{r}^i}{\partial \theta^i_Q}]$, $\boldsymbol{\Upsilon}_{f}=[\frac{\partial \mathbf{r}^i}{\partial f^i_1},\dots,\frac{\partial \mathbf{r}^i}{\partial f^i_Q}]$, $\boldsymbol{\Upsilon}_{ \mathcal{R}({h})}=[\frac{\partial \mathbf{r}^i}{\partial  \mathcal{R}({h}^i_1)},\dots,\frac{\partial \mathbf{r}^i}{\partial  \mathcal{R}({h}^i_Q)}]$, $\boldsymbol{\Upsilon}_{ \mathcal{I}({h})}=[\frac{\partial \mathbf{r}^i}{\partial  \mathcal{I}({h}^i_1)},\dots,\frac{\partial \mathbf{r}^i}{\partial  \mathcal{I}({h}^i_Q)}]$, $\boldsymbol{\Upsilon}_{ \mathcal{R}(\beta^r)}=[\frac{\partial \mathbf{r}^i}{\partial  \mathcal{R}(\beta^r_1)},\dots,\frac{\partial \mathbf{r}^i}{\partial  \mathcal{R}(\beta^r_Q)}]$, and $\boldsymbol{\Upsilon}_{ \mathcal{I}({\beta^r})}=[\frac{\partial \mathbf{r}^i}{\partial  \mathcal{I}(\beta^r_1)},\dots,\frac{\partial \mathbf{r}^i}{\partial  \mathcal{I}(\beta^r_Q)}]$.
Thus, the FIM can be expressed as \eqref{eq:4-FIM}.
The CRLB can be derived by populating the FIM with the previously computed partial derivatives and subsequently extracting the diagonal entries from the inverse of the FIM.

\section{Simulation Results}
\label{sec:simulation}
In this section, numerous simulation results are provided to verify the effectiveness and superior performance of the proposed R-ISABC system design.

The radar carrier frequency $f_c$, radar period $T_r$, BD symbol period $T_b$, sampling interval $T_s$, and number of target-BDs are set to $77\,\text{GHz}$, $65\,\mu\text{s}$, $8.125\,\mu\text{s}$, $0.1625\,\mu\text{s}$, and $5$, respectively. 
Based on these settings, the values of $\{K, L, N_s\}$ are computed to be $16$, $8$, and $50$.
Besides, the radar bandwidth is set to $1\,\text{GHz}$.
The numbers of antennas at RX~1 and RX~2 are configured as $\{M_1, M_2\} = (64, 64)$. 
Moreover, the BDs employ BPSK modulation, and thus the achievable transmission rate is $12.3\,\text{kbps}$.

The position coordinates of the TX, RX~1, and RX~2 are set to $(0\,\text{m}, 0\,\text{m})$, $(200\,\text{m}, 60\,\text{m})$, and $(200\,\text{m}, -60\,\text{m})$, respectively.
The position coordinates of $Q$ target-BDs are randomly generated within a rectangular region, where the $x$-axis coordinates are uniformly distributed over $[20\,\text{m},\,180\,\text{m}]$ and the $y$-axis coordinates are uniformly distributed over $[-150\,\text{m},\,150\,\text{m}]$.
Two velocity components of $Q$ target-BDs are also randomly generated, where both the $x$-axis velocity components and the $y$-axis velocity components are uniformly distributed over $[-30\,\text{m/s},\,30\,\text{m/s}]$.
The selection of $N_i$ is similar to the design of the cyclic prefix (CP) length in OFDM systems \cite{re:lte-book-2010}. 
In OFDM systems, the CP length is designed based on the maximum delay spread of the channel. 
Likewise, to avoid the ISI, $N_i$ does not exceed its maximum allowable value, i.e., $ N_s + N_{q_1}^i - N_g - N_{q_2}^i$.  
Without loss of generality, we set the guard interval as $N_g = N_{q_2}^i+1$.
Based on this configuration, we can compute the minimum value of $N_{q_1}^i$, i.e., $\min(N_{q_1}^i) = 1$, and the maximum value of $N_{q_2}^i$, i.e., $\max(N_{q_2}^i) = 6$.
Furthermore, we can obtain the lower bound of $N_s + N_{q_1}^i - N_g - N_{q_2}^i$, i.e., $\min(N_s + N_{q_1}^i - N_g - N_{q_2}^i) = 38$. 
Therefore, in our simulations, we set $N_i = \min(N_s + N_{q_1}^i - N_g - N_{q_2}^i) = 38$, which ensures that the truncation operation remains valid regardless of how the $Q$ target-BDs are distributed within the rectangular region.
Furthermore, this also eliminates the need to estimate the delays, thereby reducing the associated resource overhead.

The channel fading is modeled as the Rician fading, with the Rice $K$-factor set to 15~dB. 
The strengths of the line-of-sight (LoS) components are determined by the corresponding ranges.  
Note that at each SNR level, multiple simulation runs are performed, where the positions and velocities are independently re-generated for each run.  
Within each run, multiple trials are further conducted. 
In each trial, the positions and velocities remain fixed, while the channel fading coefficients are generated according to the corresponding Rician distributions.
In addition, the average SNR of each target-BD is adopted as the horizontal axis in the subsequent simulation figures.
Besides, root mean square error (RMSE) is employed to assess the accuracy of the AoA estimation, Doppler frequency estimation, position estimation, and velocity estimation, while bit error rate (BER) is utilized to evaluate the performance of BD data transmission.

We consider three simulation cases, where Case~1 serves as the baseline configuration.
Case~2 adopts fewer antenna elements than Case~1, enabling us to evaluate how the proposed parameter estimation and BD symbol detection framework behaves under different antenna array sizes.
Case~3 uses a smaller parameter coherence time $T_c$. 
By comparing Case~1 and Case~3, we illustrate the impact of different coherence times on the performance of the proposed design.
All other simulation parameters remain identical across the three cases, and are given above. 
For clarity, we use a concise notation.
For example, the notation of Case~1 (64, 64, 1.06, 16) represents that the antenna numbers $(M_1, M_2)$ of the two RXs, the coherence time $T_c$, and the number $K$ of radar periods are set to $(64, 64)$, $1.04\,\text{ms}$, and $16$, respectively.

\subsection{Parameter Estimation Performance}

In \eqref{eq:received-signal-sum-tensor-rank1-noise}, the presence of the BD symbol $\alpha_{q,k,l}$ in $\mathbf{x}_{q,l}^i$ disrupts the structural property of $\mathbf{x}_{q,l}^i$.  
In addition, the unknown radar waveform $\mathbf{c}^i_{q,l}$ further complicates the parameter estimation problem in this paper, rendering many widely used parameter estimation methods in radar systems such as the FFT method \cite{re:fft-passive} inapplicable to the problem.
Thus, we can only design Baseline~1 based on a path-separation approach \cite{re:path} to serve as a reference for evaluating the accuracy of parameter estimation. 
Particularly, we first employ the FFT method to estimate $Q$ AoAs of target-BDs. 
Then, based on the estimated AoAs, the maximal-ratio combining (MRC) method is applied to extract $Q$ signal components of target-BDs, and SVD is employed to estimate $\{\mathbf{X}_l^i\}_{l\in \mathbb{L}}$ from $Q$ extracted signals. 
Finally, the Doppler frequency estimation method in Section \ref{sec:dop} is utilized to estimate the Doppler frequencies of $Q$ target-BDs from the estimated $\{\mathbf{X}_l^i\}_{l\in \mathbb{L}}$.

\begin{figure}[htb]
	\centering
	\includegraphics[height=7.5cm,width=9.3cm]{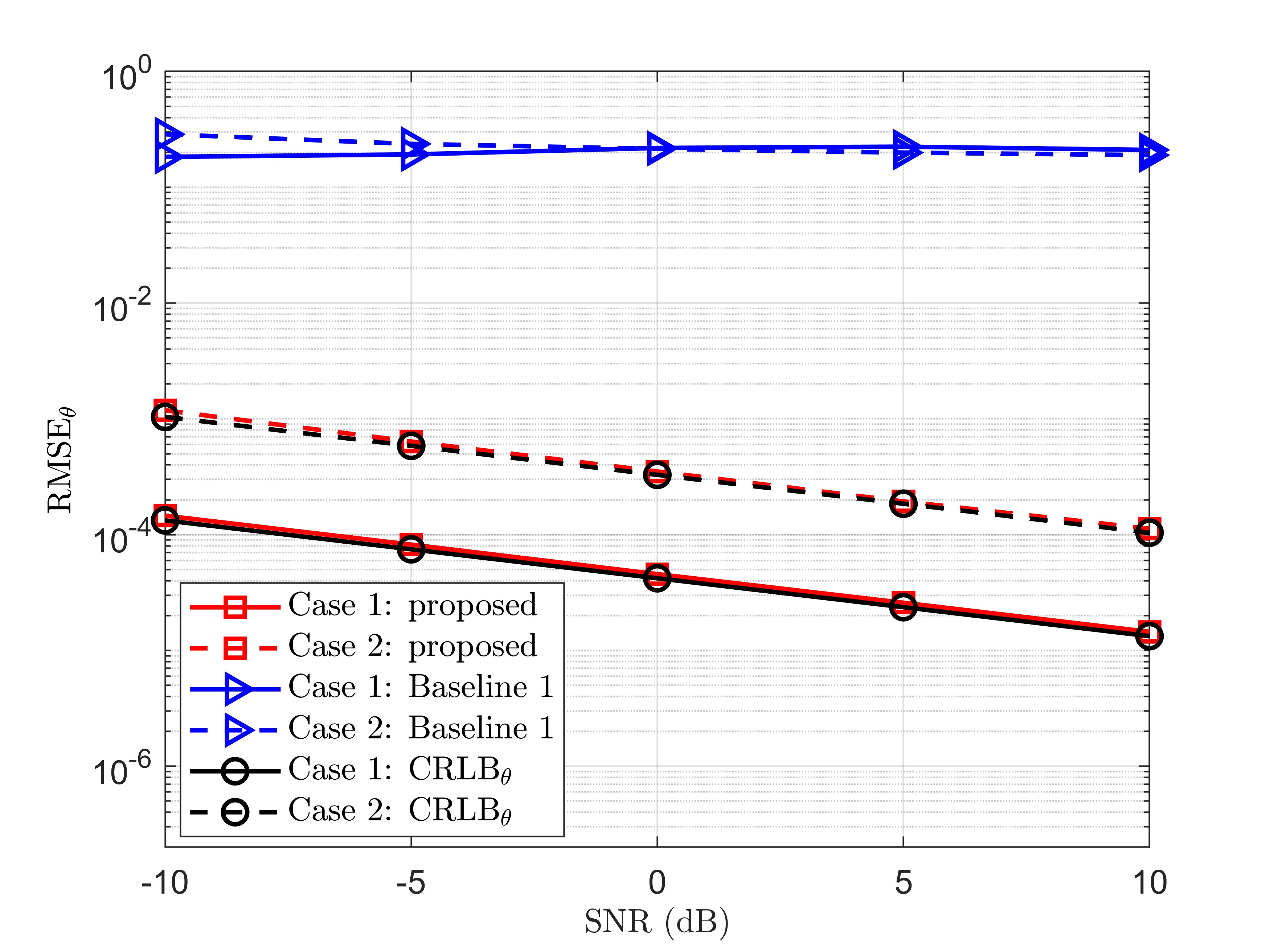}
	\caption{RMSEs of AoA estimation and the corresponding CRLBs versus SNR in Case 1 (64, 64, 1.04, 16) and Case 2 (16, 16, 1.04, 16).}
	\label{fig:theta}
\end{figure}

Fig. \ref{fig:theta} demonstrates the RMSEs of AoA estimation (denoted by $\textrm{RMSE}_{\theta}$) and the corresponding CRLBs (denoted by $\textrm{CRLB}_{\theta}$) versus SNR in Case 1 and Case 2.
As illustrated in Fig. \ref{fig:theta}, increasing antenna numbers of two RXs can effectively reduce the $\textrm{RMSE}_{{\theta}}$ of the proposed design.
Besides, when SNR exceeds $-$10 dB, in Case 1 or Case 2, the $\textrm{RMSE}_{\theta}$ of the proposed design can stay below $10^{-3}$ radians and closely approaches the corresponding $\textrm{CRLB}_{{\theta}}$.
This demonstrates the high effectiveness of the proposed design in estimating AoAs.
Moreover, the proposed design consistently outperforms Baseline 1 in terms of AoA estimation.
The poor performance of Baseline~1 is due to the random placement of the $Q$ target-BDs. 
When two or more target-BDs are closely located such that their AoAs fall within the same FFT algorithm's resolution grid, path separation fails and the estimation performance degrades. 
By comparing Baseline~1 with our proposed framework, we show that the proposed framework remains robust even in the challenging scenario of closely spaced target-BDs.

\begin{figure}[htb]
	\centering
	\includegraphics[height=7.5cm,width=9.3cm]{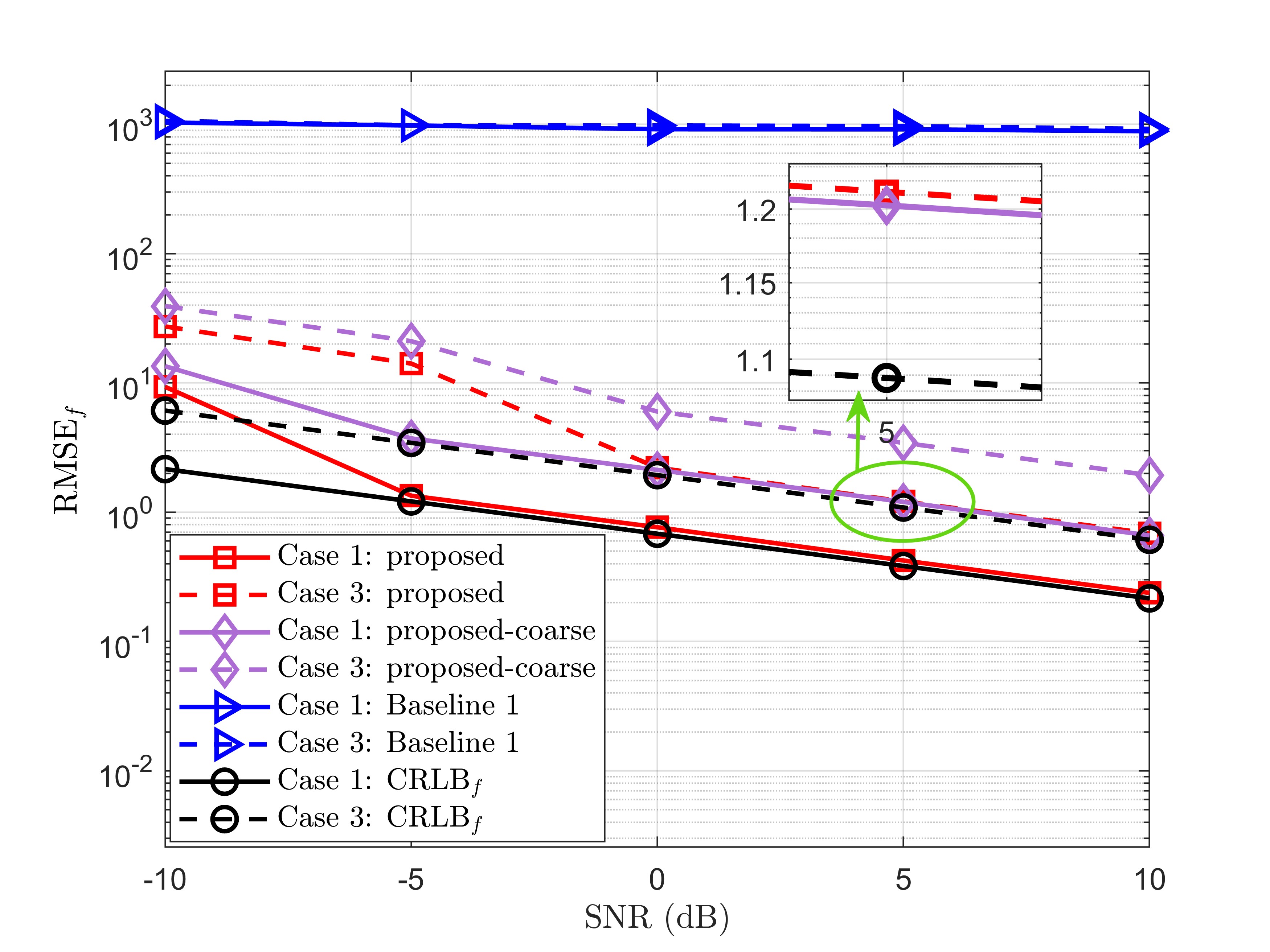}
	\caption{RMSEs of the Doppler frequency estimation and the corresponding CRLBs versus SNR in Case 1 (64, 64, 1.04, 16) and Case 3 (64, 64, 0.52, 8).}
	\label{fig:f}
\end{figure}

Fig. \ref{fig:f} portrays the RMSEs of the Doppler frequency estimation (denoted by $\textrm{RMSE}_{f}$) and the corresponding CRLBs (denoted by $\textrm{CRLB}_{f}$) versus SNR in Case 1 and Case 3, where “proposed-coarse” denotes the $\textrm{RMSE}_{f}$ of the coarse estimates $\{\hat{f}_{q,0}^i\}_{q\in \mathbb{Q}}^{i\in \mathbb{I}}$.
As depicted in Fig \ref{fig:f}, a larger channel coherence time can effectively reduce the $\textrm{RMSE}_{f}$ of the proposed design.
Besides, in Case 1 or Case 3, the $\textrm{RMSE}_{f}$ of the proposed design reaches the corresponding $\textrm{CRLB}_{f}$ when SNR surpasses 0 dB, indicating the exceptional estimation accuracy of our proposed design for the Doppler frequencies.
Moreover, by comparing the curves labeled as “proposed” and the curves labeled as “proposed-coarse”, it is evident that, leveraging the demodulated BD data symbols for re-estimating the Doppler frequencies significantly reduces $\textrm{RMSE}_{f}$.
Similarly, the Doppler frequency estimation performance of the proposed design outperforms that of Baseline 1. 
It is worth noting that the $\textrm{RMSE}_{f}$ of Baseline 1 also remains insensitive to increasing SNR, a phenomenon resulting from its inability to function effectively when two or more target BDs are situated in close proximity. 

\begin{figure}[htb]
	\centering
	\includegraphics[height=7.5cm,width=9.3cm]{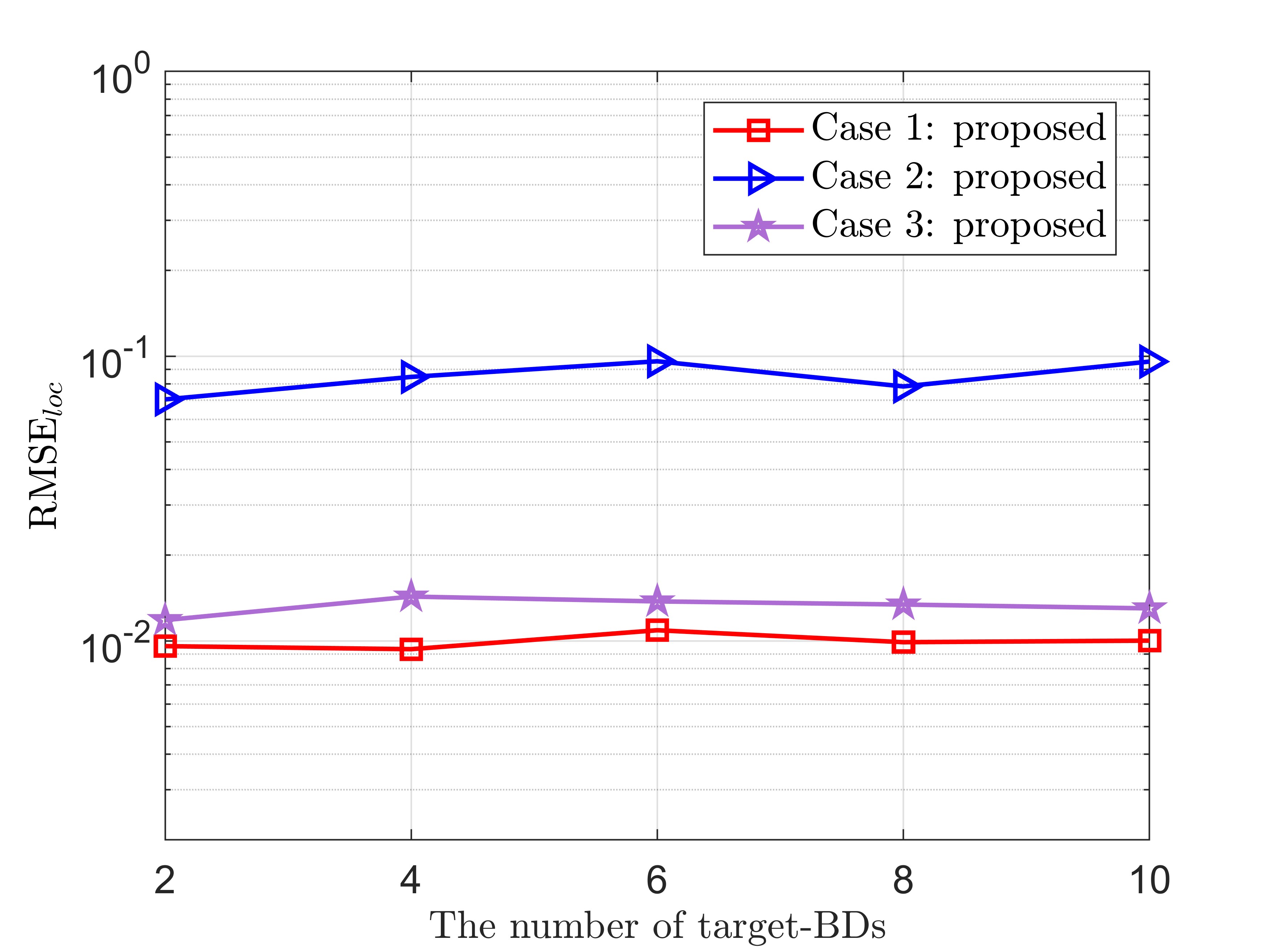}
	\caption{RMSEs of position estimation versus the number of target-BDs at SNR $= 5$ dB in Case 1 (64, 64, 1.04, 16), Case 2 (16, 16, 1.04, 16), and Case 3 (64, 64, 0.52, 8).}
	\label{fig:loc}
\end{figure}

Fig. \ref{fig:loc} depicts the RMSEs of position estimation (denoted by $\textrm{RMSE}_{loc}$) versus the number of targets at SNR $= 5$ dB in Case 1, Case 2, and Case 3.
It can be observed that, increasing antenna numbers of two RXs or having a larger channel coherence time can effectively reduce the $\textrm{RMSE}_{{loc}}$ of the proposed design.
As the number of target-BDs increases, $\textrm{RMSE}_{loc}$ remains stable with only minor fluctuations, which verifies the scalability and robustness of the proposed design.
Moreover, in three cases, $\textrm{RMSE}_{loc}$ can achieve a level of $10^{-1}$ m, underscoring the high precision of the proposed design in sensing the positions of target-BDs.

\begin{figure}[htb]
	\centering
	\includegraphics[height=7.5cm,width=9.3cm]{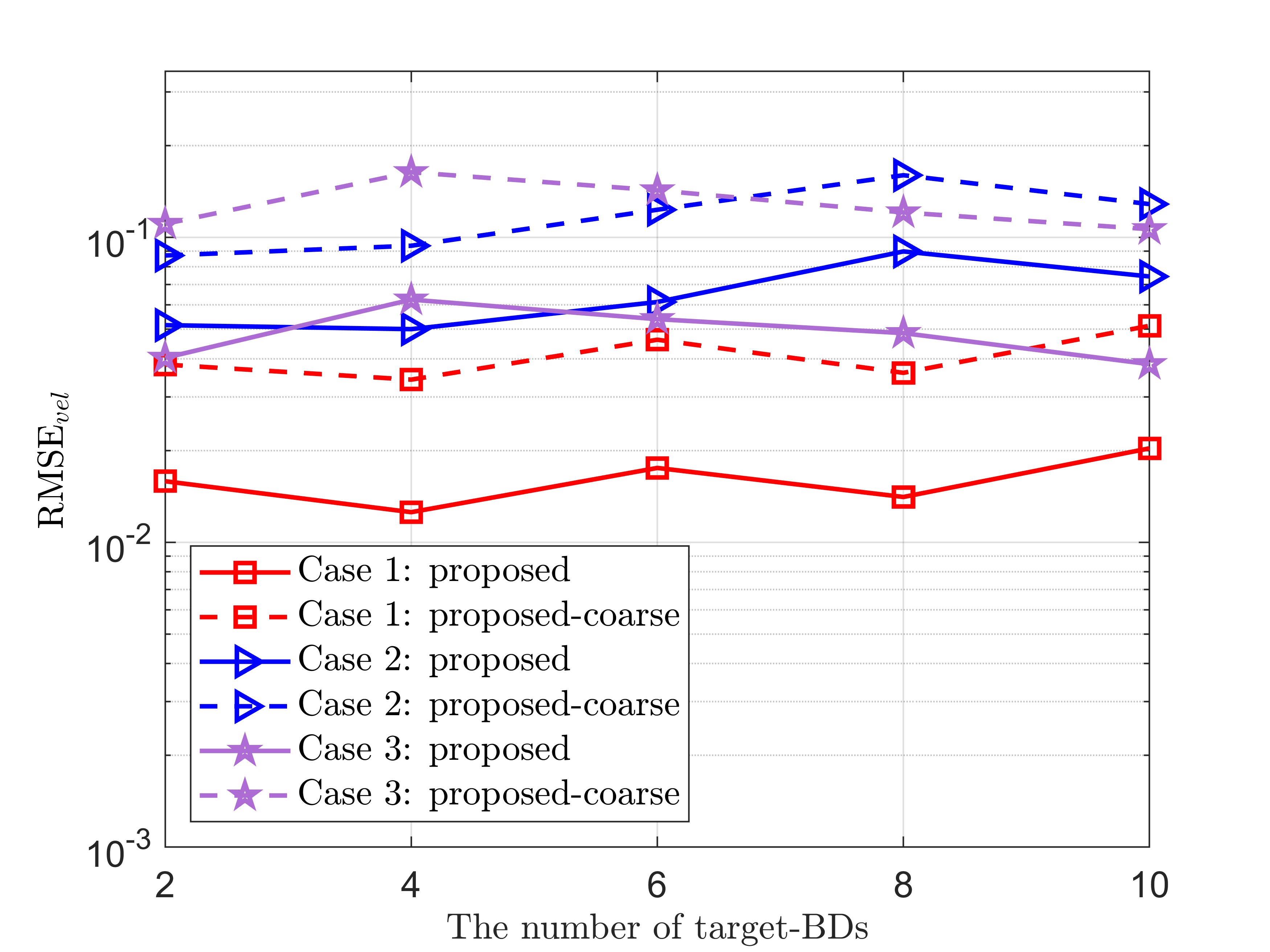}
	\caption{RMSEs of velocity estimation versus the number of target-BDs at SNR $= 5$ dB in Case 1 (64, 64, 1.04, 16), Case 2 (16, 16, 1.04, 16), and Case 3 (64, 64, 0.52, 8).}
	\label{fig:vel}
\end{figure}

Fig. \ref{fig:vel} illustrates the RMSEs of velocity estimation (denoted by $\textrm{RMSE}_{vel}$) versus the number of targets at SNR $= 5$ dB in Case 1, Case 2, and Case 3, where “proposed-coarse” denotes the $\textrm{RMSE}_{vel}$ obtained by the coarse estimates $\{\hat{f}_{q,0}^i\}_{q\in \mathbb{Q}}^{i\in \mathbb{I}}$.
Similarly, increasing antenna numbers of two RXs or having a larger channel coherence time can effectively reduce the $\textrm{RMSE}_{vel}$ of the proposed design.
With the number of target-BDs increasing, $\textrm{RMSE}_{vel}$ remains stable with only minor fluctuations, which verifies the scalability and robustness of the proposed design.
It can be observed that, in three cases, $\textrm{RMSE}_{vel}$ stays below the level of $10^{-1}\, \text{m/s}$, delivering highly precise velocity estimation. 
Furthermore, while the approach of re-estimating velocities using the detected data symbols can enhance accuracy, the precision obtained solely from the pilot symbols is also satisfactory. 
For instance, in Case 1, the $\textrm{RMSE}_{vel}$ achieved by only using the pilot symbols drops below $10^{-1}\, \text{m/s}$.

\subsection{BD Data Transmission Performance}

Owing to the presence of the BD symbol $\alpha_{q,k,l}$ in $\mathbf{x}_{q,l}^i$ and the unknown waveform $\mathbf{c}^i_{q,l}$, we also do not find any existing BD symbol detection algorithms that can be directly applied to the BD symbol detection problem in the R-ISABC system. 
Fortunately, we note that \cite{re:radar-ambc-2023} employs radar signals to enable an AmBC system and is able to detect BD symbols without requiring knowledge of the explicit radar waveform. 
Considering that the system configuration in \cite{re:radar-ambc-2023} is similar to that of our R-ISABC system from the BC perspective, from \cite{re:radar-ambc-2023}, we select two representative frame-by-frame encoding/decoding strategies as benchmarks for comparison.
In particular, one employs low-rate orthogonal codewords, as described in [(19) in \cite{re:radar-ambc-2023}], denoted as Baseline 2, while the other scheme adopts high-rate non-orthogonal codewords, as detailed in [(23) in \cite{re:radar-ambc-2023}], designated as Baseline 3.

\begin{figure}[htb]
	\centering
	\includegraphics[height=7.5cm,width=9.3cm]{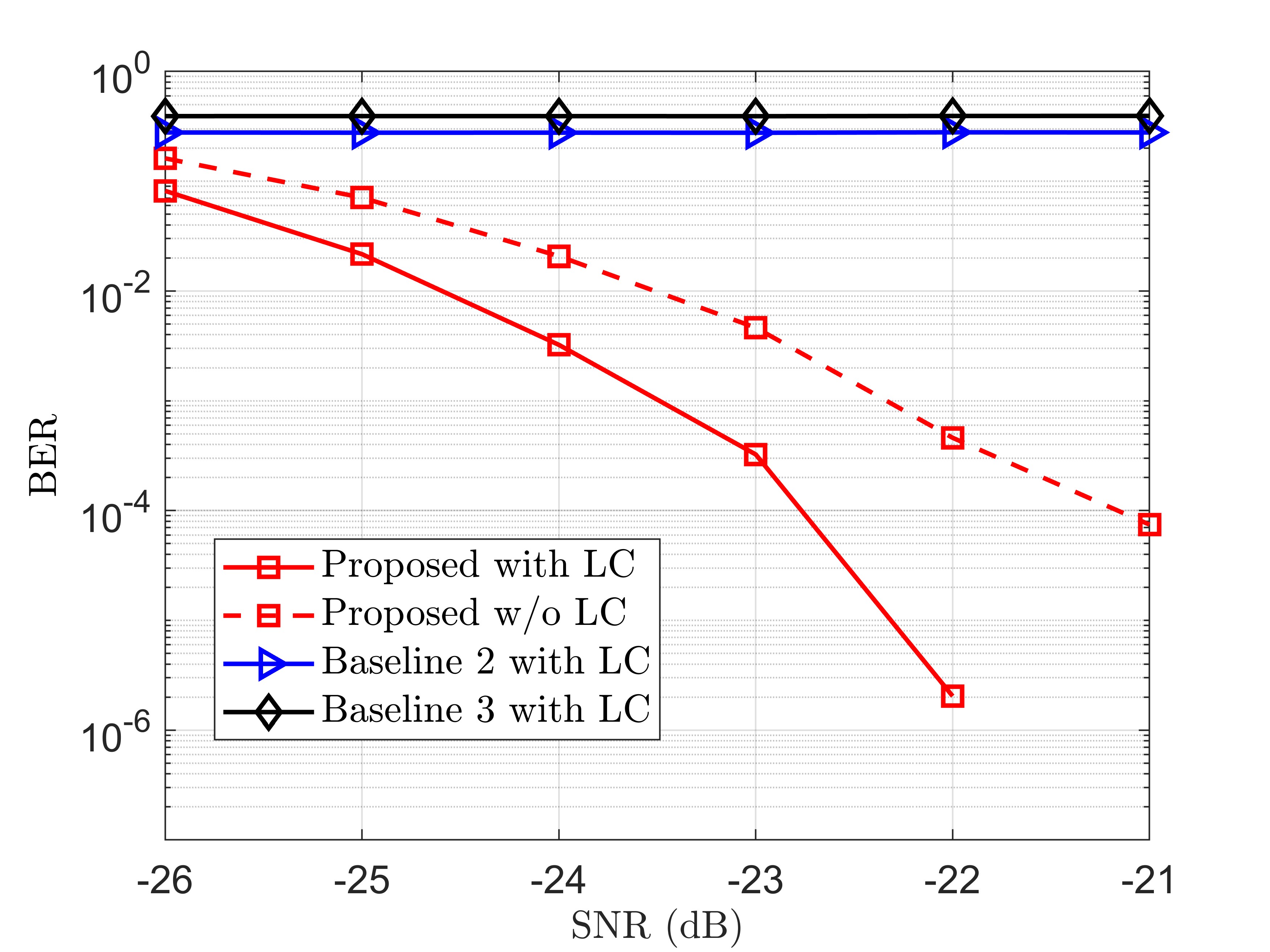}
	\caption{BERs versus SNR in Case 1 (64, 64, 1.04, 16).}
	\label{fig:ber-case1}
\end{figure}
\begin{figure}[htb]
	\centering
	\includegraphics[height=7.5cm,width=9.3cm]{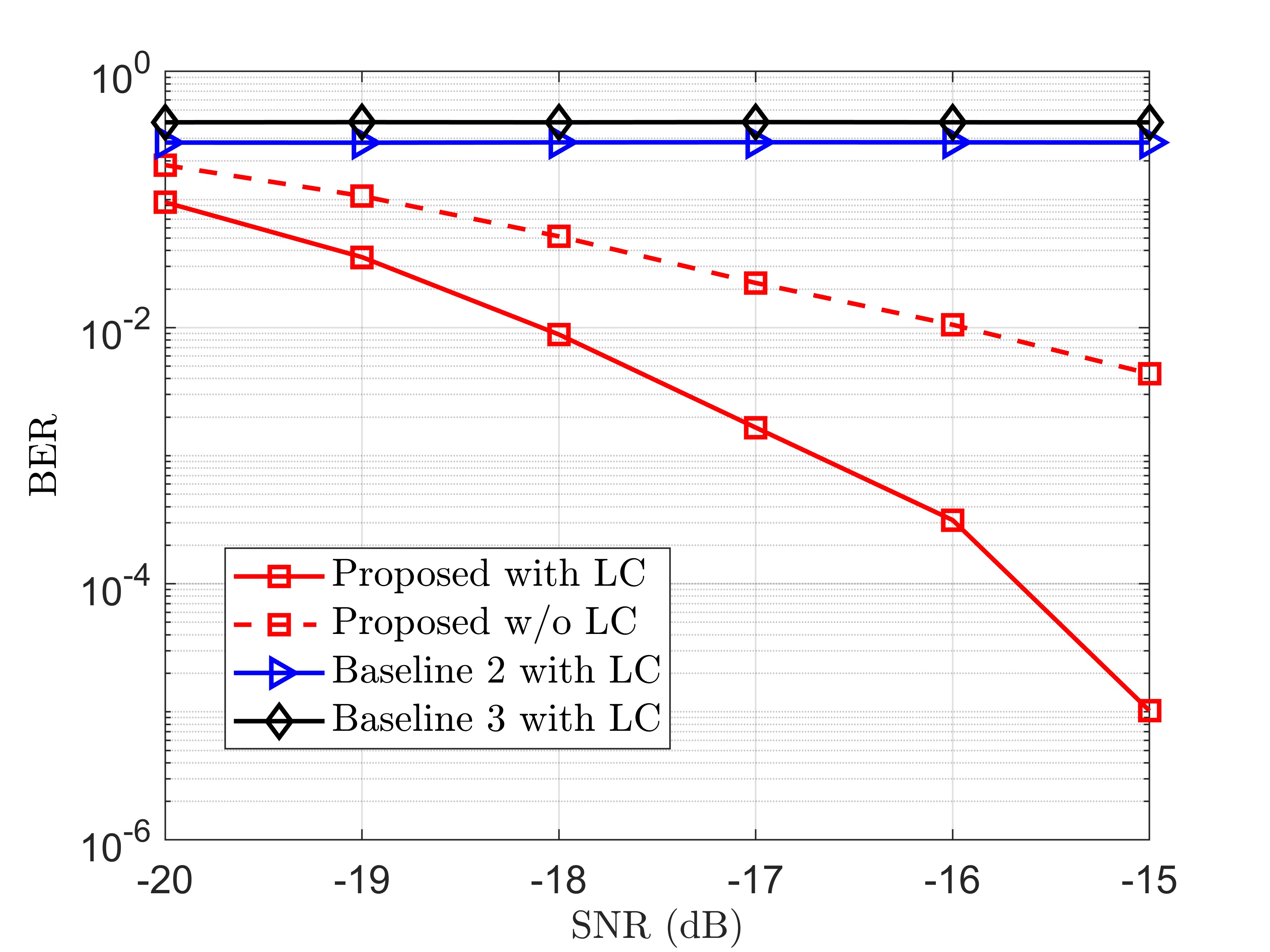}
	\caption{BERs versus SNR in Case 2 (16, 16, 1.04, 16).}
	\label{fig:ber-case2}
\end{figure}
\begin{figure}[htb]
	\centering
	\includegraphics[height=7.5cm,width=9.3cm]{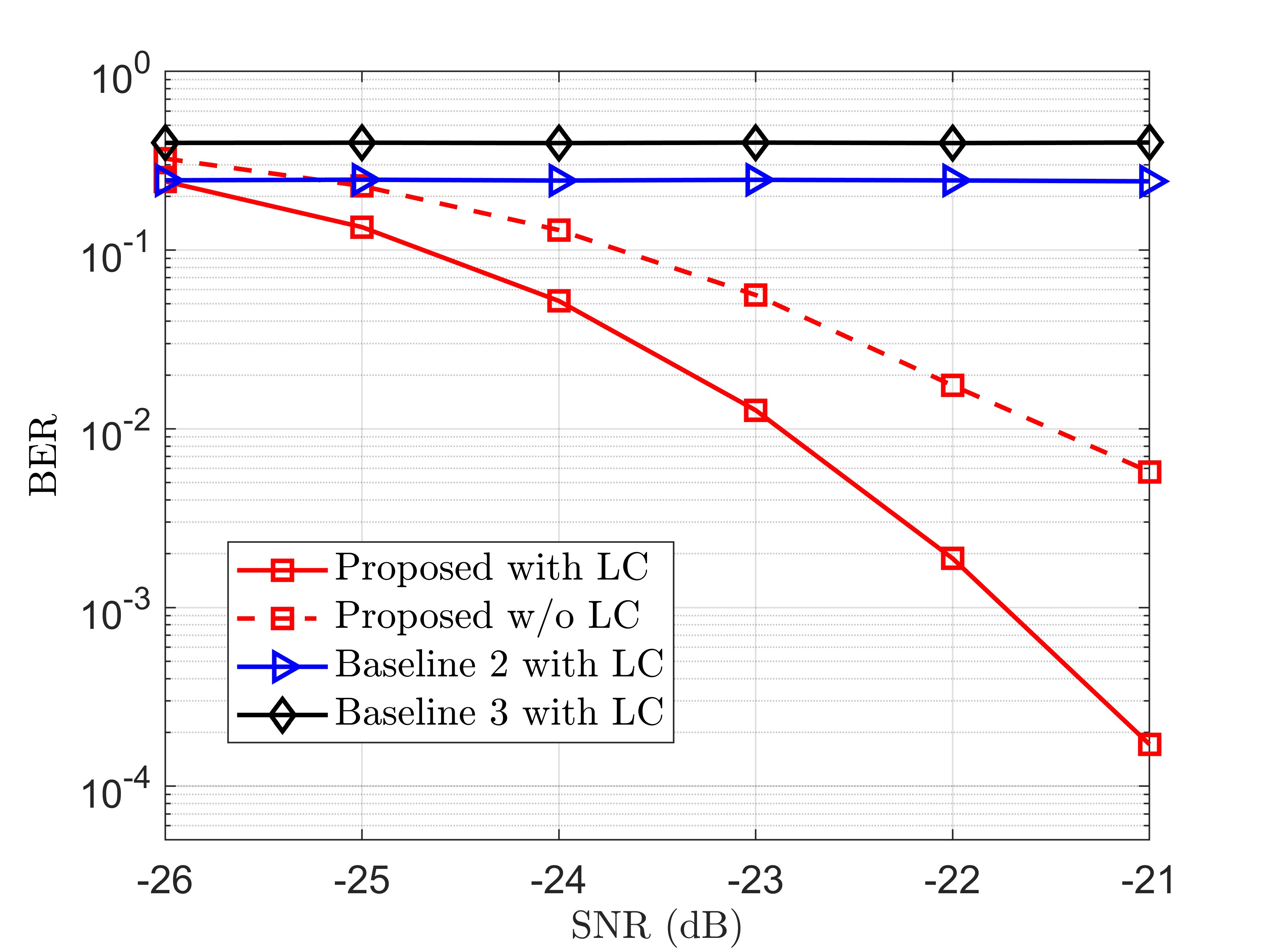}
	\caption{BERs versus SNR in Case 3 (64, 64, 0.52, 8).}
	\label{fig:ber-case3}
\end{figure}

Fig. \ref{fig:ber-case1}, Fig. \ref{fig:ber-case2}, and Fig. \ref{fig:ber-case3} portray the BERs of data detection versus SNR in Case 1, Case 2, and Case 3, respectively.
The legend “Proposed with LC” represents that the link combination module is adopted, while the legend “Proposed w/o LC” suggests that the link combination module is not utilized.
As observed, with the proposed scheme adopted, BER decreases with increasing SNR, while employing a greater number of antennas or having a larger channel coherence time can effectively reduce BER.
Moreover, as shown in three figures, under all three cases, the proposed design demonstrates superior performance compared to the two existing baselines in \cite{re:radar-ambc-2023}. 
Notably, Baseline 2 and Baseline 3 are applicable only to static scenarios and fail in mobile scenarios considered in this work, while our proposed design with the link combination module maintains high reliability even at low SNR levels, such as $-$22 dB in Case 1, enabling effective data transmission under challenging conditions.
Additionally, by comparing the curves labeled as “Proposed with LC” and the curves labeled as “Proposed w/o LC” in three cases, it is clear that employing the link combination module can substantially enhance BD data detection performance, leading to notable improvements in reliability.

\section{Conclusion}
\label{sec:conclu}

In this paper, we proposed a novel design for R-ISABC system in mobile scenarios for 6G networks.
We first formulated the received multi-antenna discrete signal model.
By leveraging the periodicity of the radar signal and rearranging the sampled signals, we reformulated the discrete signal model into explicit third-order tensor models.
Next, we designed an SVD- and EVD-based CPD scheme, and then proposed a joint parameter estimation and BD symbol detection framework to estimate the AoAs and Doppler frequencies of targets as well as detect the corresponding BD symbols.
We then formulated the estimation expressions for the positions and velocities of targets.
We also derived the CRLB performance of parameter estimation.
Finally, numerous simulation results have been provided to verify the effectiveness and superior performance of the proposed R-ISABC system design.

\bibliographystyle{IEEEtran}
\bibliography{R-ISABC}

\begin{thebibliography}{10}
\providecommand{\url}[1]{#1}
\csname url@samestyle\endcsname
\providecommand{\newblock}{\relax}
\providecommand{\bibinfo}[2]{#2}
\providecommand{\BIBentrySTDinterwordspacing}{\spaceskip=0pt\relax}
\providecommand{\BIBentryALTinterwordstretchfactor}{4}
\providecommand{\BIBentryALTinterwordspacing}{\spaceskip=\fontdimen2\font plus
\BIBentryALTinterwordstretchfactor\fontdimen3\font minus
  \fontdimen4\font\relax}
\providecommand{\BIBforeignlanguage}[2]{{%
\expandafter\ifx\csname l@#1\endcsname\relax
\typeout{** WARNING: IEEEtran.bst: No hyphenation pattern has been}%
\typeout{** loaded for the language `#1'. Using the pattern for}%
\typeout{** the default language instead.}%
\else
\language=\csname l@#1\endcsname
\fi
#2}}
\providecommand{\BIBdecl}{\relax}
\BIBdecl

\bibitem{re:my-paper-2025-1}
S.~Zeng, X.~Kuai, and Y.-C. Liang, ``Radar-enabled integrated sensing and
  backscatter communication systems,'' in \emph{Proc. IEEE Int. Conf. Commun.},
  2025, pp. 4050--4055.

\bibitem{re:gpntts2024}
N.~González-Prelcic, M.~F. Keskin, O.~Kaltiokallio, M.~Valkama, D.~Dardari,
  X.~Shen, Y.~Shen, M.~Bayraktar, and H.~Wymeersch, ``The integrated sensing
  and communication revolution for {6G}: Vision, techniques, and
  applications,'' \emph{Proc. IEEE}, pp. 1--0, 2024.

\bibitem{re:book-radar-2012}
J.~Eaves and E.~Reedy, \emph{Principles of modern radar}.\hskip 1em plus 0.5em
  minus 0.4em\relax Springer Science \& Business Media, 2012.

\bibitem{re:bistatic-radar-2005}
N.~J. Willis, \emph{Bistatic radar}.\hskip 1em plus 0.5em minus 0.4em\relax
  SciTech Publishing, 2005, vol.~2.

\bibitem{re:multistatic-radar-2018}
V.~S. Chernyak, \emph{Fundamentals of multisite radar systems: multistatic
  radars and multistatic radar systems}.\hskip 1em plus 0.5em minus 0.4em\relax
  Routledge, 2018.

\bibitem{re:lawn-2025}
W.~Yuan, Y.~Cui, J.~Wang, F.~Liu, G.~Sun, T.~Xiang, J.~Xu, S.~Jin, D.~Niyato,
  S.~Coleri \emph{et~al.}, ``From ground to sky: Architectures, applications,
  and challenges shaping low-altitude wireless networks,'' \emph{arXiv preprint
  arXiv:2506.12308}, 2025.

\bibitem{re:vehicle-plate-2016}
H.~Saghaei, ``Proposal for automatic license and number plate recognition
  system for vehicle identification,'' \emph{arXiv preprint arXiv:1610.03341},
  2016.

\bibitem{re:ambc-2013}
V.~Liu, A.~Parks, V.~Talla, S.~Gollakota, D.~Wetherall, and J.~R. Smith,
  ``Ambient backscatter: Wireless communication out of thin air,'' \emph{ACM
  SIGCOMM Comput. Commun. Rev}, vol.~43, no.~4, pp. 39--50, 2013.

\bibitem{re:ambc-performance-2016}
G.~Wang, F.~Gao, R.~Fan, and C.~Tellambura, ``Ambient backscatter communication
  systems: Detection and performance analysis,'' \emph{IEEE Trans. Commun.},
  vol.~64, no.~11, pp. 4836--4846, 2016.

\bibitem{re:modulation-2016}
G.~Yang, Y.-C. Liang, R.~Zhang, and Y.~Pei, ``Modulation in the air:
  Backscatter communication over ambient {OFDM} carrier,'' \emph{IEEE Trans.
  Wireless Commun.}, vol.~66, no.~3, pp. 1219--1233, 2018.

\bibitem{re:bc-ris-2022}
Y.-C. Liang, Q.~Zhang, J.~Wang, R.~Long, H.~Zhou, and G.~Yang, ``Backscatter
  communication assisted by reconfigurable intelligent surfaces,'' \emph{Proc.
  IEEE}, vol. 110, no.~9, pp. 1339--1357, 2022.

\bibitem{re:bc-multiple-access-2018}
J.~Guo, X.~Zhou, S.~Durrani, and H.~Yanikomeroglu, ``Design of non-orthogonal
  multiple access enhanced backscatter communication,'' \emph{IEEE Trans.
  Wireless Commun.}, vol.~17, no.~10, pp. 6837--6852, 2018.

\bibitem{re:bc-yuanxing-2022}
K.~M. Bae, N.~Ahn, Y.~Chae, P.~Pathak, S.-M. Sohn, and S.~M. Kim,
  ``Omniscatter: extreme sensitivity mmwave backscattering using commodity
  {FMCW} radar,'' in \emph{Proc. 20th Annu. Int. Conf. Mobile Syst. Appl.
  Serv.}, 2022, pp. 316--329.

\bibitem{re:bc-survey-2023}
T.~Jiang, Y.~Zhang, W.~Ma, M.~Peng, Y.~Peng, M.~Feng, and G.~Liu, ``Backscatter
  communication meets practical battery-free internet of things: A survey and
  outlook,'' \emph{IEEE Commun. Surveys Tuts.}, vol.~25, no.~3, pp. 2021--2051,
  2023.

\bibitem{re:sr-concept-2020}
R.~Long, Y.-C. Liang, H.~Guo, G.~Yang, and R.~Zhang, ``Symbiotic radio: A new
  communication paradigm for passive internet of things,'' \emph{IEEE Internet
  Things J.}, vol.~7, no.~2, pp. 1350--1363, 2020.

\bibitem{re:isabc-songminshixiong-2025}
S.~Li, J.~Chen, J.~Ge, and Y.-C. Liang, ``Integrated sensing and backscatter
  communication for target identification and parameter estimation,''
  \emph{IEEE Trans. Wireless Commun.}, pp. 1--1, 2025.

\bibitem{re:isabc-xinyueshijie-2024}
X.~Xu, T.~Huang, X.~Kuai, and Y.-C. Liang, ``Joint localization and signal
  detection for ambient backscatter communication systems,'' \emph{IEEE Trans.
  Wireless Commun.}, pp. 1--1, 2024.

\bibitem{re:isabc-yuanming-performance-2024}
Y.~Tian, D.~Wang, C.~Huang, and W.~Zhang, ``Performance trade-off of integrated
  sensing and communications for multi-user backscatter systems,'' \emph{IEEE
  Trans. Wireless Commun.}, vol.~23, no.~11, pp. 17\,310--17\,323, 2024.

\bibitem{re:isabc-zongyao-bisac-2024}
\BIBentryALTinterwordspacing
Z.~Zhao, Y.~Dong, T.~Wei, X.-P. Zhang, X.~Tang, and Z.~Liu, ``B-isac:
  Backscatter integrated sensing and communication for {6G IoE} applications,''
  2024. [Online]. Available: \url{https://arxiv.org/abs/2407.19235}
\BIBentrySTDinterwordspacing

\bibitem{re:r-isabc-2015}
I.~Cnaan-On, S.~J. Thomas, J.~L. Krolik, and M.~S. Reynolds, ``Multichannel
  backscatter communication and ranging for distributed sensing with an {FMCW}
  radar,'' \emph{IEEE Trans. Microw. Theory Tech.}, vol.~63, no.~7, pp.
  2375--2383, 2015.

\bibitem{re:r-isabc-2023-1}
K.~Qian, L.~Yao, K.~Zheng, X.~Zhang, and T.~N. Ng, ``Uniscatter: a metamaterial
  backscatter tag for wideband joint communication and radar sensing,'' in
  \emph{Proc. 29th Annu. Int. Conf. Mobile Comput. Netw.}, 2023, pp. 1--16.

\bibitem{re:r-isabc-2023-2}
H.~Lu, M.~Mazaheri, R.~Rezvani, and O.~Abari, ``A millimeter wave backscatter
  network for two-way communication and localization,'' in \emph{Proc. of ACM
  SIGCOMM}, 2023, pp. 49--61.

\bibitem{re:r-isabc-2024}
R.~Okubo, L.~Jacobs, J.~Wang, S.~Bowers, and E.~Soltanaghai, ``Integrated
  two-way radar backscatter communication and sensing with low-power iot
  tags,'' in \emph{Proceedings of the ACM SIGCOMM 2024 Conference}, 2024, pp.
  327--339.

\bibitem{re:radar-ambc-2023}
L.~Venturino, E.~Grossi, M.~Lops, J.~Johnston, and X.~Wang, ``Radar-enabled
  ambient backscatter communications,'' \emph{IEEE Trans. Wireless Commun.},
  vol.~22, no.~12, pp. 8666--8680, 2023.

\bibitem{re:radar-ambc-2024}
L.~Venturino, E.~Grossi, J.~Johnston, M.~Lops, and X.~Wang, ``Semi-blind
  multi-tag ambient backscatter communications using radar signals,''
  \emph{IEEE Trans. Wireless Commun.}, vol.~23, no.~12, pp. 19\,870--19\,884,
  2024.

\bibitem{re:passive-radar-book-2022}
H.~D. Griffiths and C.~J. Baker, \emph{An introduction to passive radar}.\hskip
  1em plus 0.5em minus 0.4em\relax Artech House, 2022.

\bibitem{re:v2x-prebeam-2021}
W.~Yuan, F.~Liu, C.~Masouros, J.~Yuan, D.~W.~K. Ng, and N.~González-Prelcic,
  ``Bayesian predictive beamforming for vehicular networks: A low-overhead
  joint radar-communication approach,'' \emph{IEEE Trans. Wireless Commun.},
  vol.~20, no.~3, pp. 1442--1456, 2021.

\bibitem{re:dl-pre-2024}
X.~Zhang, W.~Yuan, C.~Liu, J.~Wu, and D.~W.~K. Ng, ``Predictive beamforming for
  vehicles with complex behaviors in isac systems: A deep learning approach,''
  \emph{IEEE J. Sel. Topics Signal Process.}, pp. 1--14, 2024.

\bibitem{re:isac-channel-2021}
J.~A. Zhang, F.~Liu, C.~Masouros, R.~W. Heath, Z.~Feng, L.~Zheng, and
  A.~Petropulu, ``An overview of signal processing techniques for joint
  communication and radar sensing,'' \emph{IEEE J. Sel. Topics Signal
  Process.}, vol.~15, no.~6, pp. 1295--1315, 2021.

\bibitem{re:isac-channel-2024}
Z.~Wei, J.~Jia, Y.~Niu, L.~Wang, H.~Wu, H.~Yang, and Z.~Feng, ``Integrated
  sensing and communication channel modeling: A survey,'' \emph{IEEE Internet
  Things J.}, vol.~12, no.~12, pp. 18\,850--18\,864, 2025.

\bibitem{re:book-radar-2005}
M.~A. Richards \emph{et~al.}, \emph{Fundamentals of radar signal
  processing}.\hskip 1em plus 0.5em minus 0.4em\relax Mcgraw-hill New York,
  2005, vol.~1.

\bibitem{re:2013study}
P.~Chen, S.~Méric, R.~El-Makhour, O.~Lafond, and M.~Himdi, ``Investigating the
  influence of rotating steel platform in the {RCS} measurement of vehicles at
  22–26 ghz for automotive radar application,'' in \emph{2013 7th European
  Conference on Antennas and Propagation (EuCAP)}, 2013, pp. 3606--3610.

\bibitem{re:fft-passive}
C.~R. Berger, B.~Demissie, J.~Heckenbach, P.~Willett, and S.~Zhou, ``Signal
  processing for passive radar using {OFDM} waveforms,'' \emph{IEEE J. Sel.
  Topics Signal Process.}, vol.~4, no.~1, pp. 226--238, 2010.

\bibitem{re:omp-passive}
K.-m. Li, X.-y. Qu, Y.~Wu, Y.-h. Xia, and W.-y. Li, ``A method for
  micro-{Doppler} extraction under passive radar based on communiction
  signal,'' in \emph{IGARSS 2019 - 2019 IEEE International Geoscience and
  Remote Sensing Symposium}, 2019, pp. 3760--3763.

\bibitem{re:cpd-lathauwer-2000}
L.~De~Lathauwer, B.~De~Moor, and J.~Vandewalle, ``A multilinear singular value
  decomposition,'' \emph{SIAM J. Matrix Anal. Appl.}, vol.~21, no.~4, pp.
  1253--1278, 2000.

\bibitem{re:lathauwer-blind-2013}
M.~Sørensen and L.~De~Lathauwer, ``Blind signal separation via tensor
  decomposition with vandermonde factor: {Canonical Polyadic Decomposition},''
  \emph{IEEE Trans. Signal Process.}, vol.~61, no.~22, pp. 5507--5519, 2013.

\bibitem{re:low-rank-zhouzhou-2017}
Z.~Zhou, J.~Fang, L.~Yang, H.~Li, Z.~Chen, and R.~S. Blum, ``Low-rank tensor
  decomposition-aided channel estimation for millimeter wave {MIMO-OFDM}
  systems,'' \emph{IEEE J. Sel. Areas Commun.}, vol.~35, no.~7, pp. 1524--1538,
  2017.

\bibitem{re:sde-vincent-2013}
H.~V. Poor, \emph{An introduction to signal detection and estimation}.\hskip
  1em plus 0.5em minus 0.4em\relax Springer Science \& Business Media, 2013.

\bibitem{re:lte-book-2010}
A.~Ghosh, J.~Zhang, J.~G. Andrews, and R.~Muhamed, \emph{Fundamentals of
  {LTE}}.\hskip 1em plus 0.5em minus 0.4em\relax Pearson Education, 2010.

\bibitem{re:path}
M.~Li, S.~Zhang, F.~Gao, P.~Fan, and O.~A. Dobre, ``A new path division
  multiple access for the massive {MIMO-OTFS} networks,'' \emph{IEEE J. Sel.
  Areas Commun.}, vol.~39, no.~4, pp. 903--918, 2021.

\end{thebibliography}

\end{document}